\documentclass[10pt,letterpaper,journal]{IEEEtran}
\usepackage[T1]{fontenc}
\usepackage{cite}
\usepackage{amsmath,amssymb,bm}
\usepackage{graphicx,booktabs,tabularx,array}
\usepackage{url}
\usepackage[hidelinks]{hyperref}
\newtheorem{proposition}{Proposition}
\let\subparagraph\relax
\usepackage{titlesec}
\titlespacing{\section}
{0pt}{8pt plus 2pt minus 1pt}{4pt plus 1pt minus 1pt}
\titlespacing{\subsection}
{0pt}{6pt plus 2pt minus 1pt}{2pt plus 1pt minus 1pt}
\renewcommand{\arraystretch}{1.2}

\newcommand{\Rmnum}[1]{\uppercase\expandafter{\romannumeral #1}}
\begin{document}
\title{Propagation-Mechanism-Dependent Wideband Near-Field Extension of the 3GPP Geometry-Based Stochastic Channel Model}

\author{Shrayan~Das,
        Tommaso~Zugno,
        Mate~Boban,
        and~Pekka~Ky\"osti%
\thanks{This work was supported in part by the Research Council of Finland (formerly the Academy of Finland) through the Multipath project under Grant 348980 and the 6G Flagship under Grant 369116.}
\thanks{Shrayan Das is with the Centre for Wireless Communications, University of Oulu, 90570 Oulu, Finland (e-mail: shrayan.das@oulu.fi).}
\thanks{Tommaso Zugno and Mate Boban are with the Advanced Wireless Technology Laboratory, Huawei Heisenberg Research Center, Munich, Germany (e-mails: tommaso.zugno@huawei.com and mate.boban@huawei.com).}
\thanks{Pekka Ky\"osti is with the Centre for Wireless Communications, University of Oulu, 90570 Oulu, Finland, and also with Keysight Technologies Finland Oy, 90630 Oulu, Finland (e-mail: pekka.kyosti@oulu.fi).}
}
\maketitle

\begin{abstract}
In 3GPP TR 38.901 Release 19, wavefront curvature is corrected at the carrier, separately for the transmit and the receive antenna arrays, although this separation is valid only for some propagation mechanisms. In the proposed wideband near-field extension, each ray is assigned an antenna-pair delay according to its mechanism: element-pair distances are used for direct rays, Release 19 effective curvature radii for scattered rays, and a virtual transmit array, constructed from the Release 19 delay and directions alone, for specular rays. For any number of reflections, this virtual array reproduces the delay, both directions, and the curvature at each array exactly; only the joint transmit--receive term depends on the image orientation, which is fixed by convention. Each antenna-pair delay sets the carrier phase and its variation across the band without a plane-wave assumption. Separate terminal corrections are shown to be exact for fixed-point scattering but not, in general, for specular reflection between extended arrays, with a phase error bounded for every image orientation. For one reflection between parallel 128-element arrays at 90 GHz, the best additive model leaves a root-mean-square delay error of 1.049 ps. In a 95-GHz eight-user urban-microcell uplink with 4096 base-station elements and 112 elements per user, a combiner designed from the Release 19 corrections incurs a mean sum-spectral-efficiency loss of 5.064 bit/s/Hz over 2 GHz relative to the matched combiner (2.321 bit/s/Hz for a uniformly random image roll). Both combiners are evaluated on the proposed channel, so the loss quantifies receiver-model mismatch, not a capacity gain.
\end{abstract}
\IEEEpeerreviewmaketitle
\section{Introduction}
\label{sec:introduction}
\subsection{Motivation}
In the 3GPP geometry-based stochastic channel model, each ray is described by a reference delay, departure and arrival angles, a power, and polarimetric coefficients~\cite{3gppR19}, and its variation across each antenna array is derived from these far-field parameters. In Clause~7.6.2.1 of TR~38.901, the phase of each transmit (Tx) and receive (Rx) antenna pair across a wide band is set by a plane-wave delay. In Clause~7.6.13, wavefront curvature is then added through spherical-wave phase corrections at the carrier frequency, for near-field (NF) propagation at the transmission/reception point (TRP) and, optionally, at the user terminal (UT). When curvature is enabled at both ends of a non-line-of-sight (NLoS) ray, the Tx and Rx corrections are computed separately from effective curvature radii. Consequently, the spatial delay of each antenna pair is the sum of a Tx-only and an Rx-only term, whatever radii are used.

Whether this additive form is physically correct depends on the propagation mechanism. When a ray is scattered at a fixed point, moving a Tx element changes only the Tx-to-scatterer segment, and moving an Rx element changes only the scatterer-to-Rx segment. The two length changes therefore add exactly, even when both wavefronts are curved. In specular reflection from an extended surface, by contrast, the reflection point moves whenever either element moves, so the reflected path length depends jointly on the two element positions. In the image method, this dependence is captured by replacing the reflected path with a straight path from a virtual Tx array behind the surface~\cite{yun2015ray}. When large arrays are used at both terminals, the distance to this virtual array contains a joint Tx--Rx term that cannot be reproduced by separate terminal corrections, even when both curvature radii equal the full path length.

A related question arises when the image method is applied within a stochastic channel model. The image of the Tx array is usually constructed from the positions and orientations of the reflecting surfaces, which a stochastic model does not provide. Instead, the center of the image is obtained from the ray length and the arrival direction alone, and an orientation consistent with both directions is obtained by a fixed half-turn rotation~\cite{11362990}. However, the actual image orientation, which sets the joint Tx--Rx term, depends on the number and arrangement of the reflections. It must therefore be established which properties of the actual image such a construction reproduces for higher-order reflections.

A further issue concerns bandwidth. The wideband delay in Clause~7.6.2.1 is defined for plane waves, whereas the spherical-wave corrections in Clause~7.6.13 are expressed at the carrier wavelength. The standard therefore does not specify how the phase of a spherical path-length change varies across a wide band. These issues become relevant when electrically large arrays are combined with wide bandwidths, as envisaged for sub-THz systems~\cite{liu2023near,wang2024tutorial}. In the present work, they are addressed by assigning to each ray an antenna-pair delay that depends on its propagation mechanism, while the stochastic ray parameters of TR~38.901 are retained.
\subsection{Related Work and Contributions}
The nonlinear spatial phase of direct and scattered paths is described by spherical-wave models~\cite{10078317}, and in~\cite{8290972}, this curvature is approximated by parabolic wavefronts while the evolution of the multipath components across the array is tracked. In addition, the transition from NF to far-field propagation~\cite{11059909} and the variation of individual multipath components across an array~\cite{10982446} have been characterized by measurements. Wavefront curvature and spatial nonstationarity~\cite{decarvalho2020non} have also been incorporated into stochastic channel models~\cite{10464808,yuan2023spatial}, and a complementary description of radiative propagation is offered by coupled plane-wave spectra~\cite{pizzo2022fourier}. In multi-bounce geometry-based models such as QuaDRiGa~\cite{jaeckel2014quadriga,jaeckel2019d2d} and COST~2100~\cite{liu2012cost2100}, a path is connected to the two terminals through first- and last-bounce scatterers or twin clusters. As for a single fixed scatterer, its spatial delay is therefore the sum of a Tx-only and an Rx-only term. For continuous linear apertures, wavenumber-division multiplexing was used in~\cite{prajapati2026holographic} to evaluate the degrees of freedom and ergodic capacity of line-of-sight (LoS) and NLoS channels, and a bivariate von Mises--Fisher distribution was used in~\cite{prajapati2026nonseparable} to describe the joint dependence of the scattered power on the departure and arrival directions. Similarly, at the level of spatial correlation, a joint dependence of the two link ends is captured by the Weichselberger model~\cite{weichselberger2006stochastic}. That joint dependence is associated with the angular power distribution, whereas here we consider a single ray with prescribed endpoint directions: can its spatial delay be split into Tx-element and Rx-element terms?

Within 3GPP, wavefront curvature is modeled through effective scattering distances~\cite{zugno2025near}. The NF and spatial-nonstationarity procedures for frequency range~3 (FR3) are described in~\cite{11327450}, and the outcomes of the Release~19 study are summarized in~\cite{poddar2025overview}. Spherical-wave propagation at higher frequencies is also discussed in ETSI and ITU-R reports~\cite{thz_etsi,M25410}. In the Release~19 reference adopted here, the stochastic channel of Clause~7.5 is combined with the separate terminal corrections of Clause~7.6.13, which reproduce the curvature at each terminal but, in general, not the joint Tx--Rx dependence of a specular path.

By contrast, the joint dependence is retained in models in which reflections are represented explicitly. Point-scatterer models were extended to imperfect reflections from large surfaces in~\cite{delbari2026reflectors}, where reflected paths were also shown to support multiuser multiplexing when the direct paths are insufficiently separated. An exact virtual-source representation for finite reflection orders was validated against ray tracing in~\cite{hu2024reflected}, and mirror sources, with specular components whose visibility varies along a physically large array, were compared with measurements in~\cite{wilding2023propagation}. In these representations, however, the image is constructed from a known reflector geometry. Within the 3GPP model, a virtual Tx array constructed from the delay and the departure and arrival directions alone was proposed and applied to sub-THz links in~\cite{11362990}, and virtual transmitters were used for channel parameter estimation in~\cite{11241080}. In these works, the virtual array is oriented by the same fixed half-turn, which coincides with the image orientation of a right-angle corner; its validity for higher-order reflections has therefore not been established. In this work, we show that this virtual array reproduces the delay, the departure and arrival directions, and the curvature at each terminal exactly for specular rays of any reflection order, and that the orientation freedom left by the far-field parameters affects only the joint Tx--Rx term.

For the wideband part, the spatial phase of each ray across the whole band is set by a single antenna-pair delay, which links the plane-wave and spherical-wave clauses of TR~38.901~\cite{3gppR19}. For plane waves, the resulting spatial-wideband effect, known in the frequency domain as beam squint, was analyzed in~\cite{wang2018spatial}. For NF beams, this frequency-dependent phase can shift the focal point across the band when transmit weights designed at the carrier are held fixed~\cite{myers2022infocus}, and phase--delay focusing was proposed in~\cite{cui2024wideband} to mitigate this beam split.

The main contributions are summarized as follows:
\begin{itemize}
\item A wideband antenna-pair channel model is formulated in which exact element-pair distances are used for LoS rays, virtual-Tx distances for the selected specular rays, and the Release~19 effective curvature radii for the remaining scattered rays. For each antenna pair, the carrier phase and its variation across the band are set by the same delay, which extends the wideband procedure of Clause~7.6.2.1 to the spherical-wave geometry of Clause~7.6.13. The virtual Tx array, obtained from the Release~19 delay and directions alone, reproduces the delay, both directions, and the curvature at each terminal exactly for any reflection order, so the orientation freedom is confined to the joint Tx--Rx term; the construction is checked against exact path lengths for up to three reflections.
\item Terminal-delay separability conditions are also established: separability holds for fixed-point scattering consistent with the ray delay and directions but generally not for specular paths between extended arrays, even with curvature radii equal to the path length. In addition, a bound that holds for every image orientation gives a sufficient condition for a prescribed phase tolerance over the band.
\item The receiver-model mismatch caused by separate terminal corrections is quantified by paired wideband uplink simulations as a function of the Tx and Rx apertures. Because the scattered-ray responses are identical in both models, the rate loss is attributed only to the specular delays; it is shown to be insensitive to the sign of the joint term and to remain at 0.42--0.76 of its half-turn value when the image roll is drawn uniformly instead of being fixed by the half-turn. The loss incurred when the Release~19 curvature corrections are applied only at the carrier is also quantified.
\end{itemize}

The reference channel and its delay representation are introduced in Section~\ref{sec:3gpp_model}. The mechanism-dependent path lengths are derived in Section~\ref{nf-extension}, the wideband channel is formed in Section~\ref{sec:synthesis}, and its computational cost is evaluated in Section~\ref{sec:complexity}. The numerical results are presented in Section~\ref{sec:evaluation}, and the proofs are provided in Appendices~\ref{app:additive_bound} and~\ref{app:additive_fit}. Vectors and matrices are denoted by bold symbols, transpose and conjugate transpose by $(\cdot)^{\rm T}$ and $(\cdot)^{\rm H}$, and the Euclidean and Frobenius norms by $\|\cdot\|$ and $\|\cdot\|_F$.
\section{Reference Channel and Delay Representation}
\label{sec:3gpp_model}
To isolate the effect of the spatial-delay geometry, the proposed model and the Release~19 reference are both expressed through antenna-pair delays, and the same frequency-dependent phase law is applied to both.
\subsection{Scope and Reference Ray Parameters}
Radiative NF propagation is represented by antenna-pair delays and prescribed ray gains. The delay of each ray is set by its propagation mechanism: direct, specular, or scattered.

For $N$ Tx elements and $M$ Rx elements, the frequency-domain channel is
\begin{equation}
 \mathbf H(f)=\mathbf H_0(f)+\sum_{l=1}^{L}\mathbf H_l(f)
 \in\mathbb C^{M\times N},
 \label{eq:channel_sum}
\end{equation}
where $\mathbf H_0$ is the LoS contribution, if present, and $L$ is the number of NLoS rays. The radio frequency is $f=f_c+\nu$, where $f_c$ is the carrier frequency and $\nu$ is the baseband offset.

The phase-center positions of the Tx and Rx elements are denoted by $\mathbf d_n^{\rm tx}$ and $\mathbf d_m^{\rm rx}$. The array centers $\mathbf d^{\rm tx}$ and $\mathbf d^{\rm rx}$ are the mean element positions, and the element offsets are $\mathbf x_n=\mathbf d_n^{\rm tx}-\mathbf d^{\rm tx}$ and $\mathbf y_m=\mathbf d_m^{\rm rx}-\mathbf d^{\rm rx}$. The unit direction vectors $\mathbf u_l^{\rm tx}$ and $\mathbf u_l^{\rm rx}$ are given by the prescribed departure and arrival angles. Each vector points away from its own array along the adjacent path segment; for LoS, each therefore points toward the opposite array center. With plane waves, the spatial delay of an antenna pair relative to the ray between the array centers is
\begin{equation}
 \Delta\tau_{l,mn}^{\rm PW}
 =-\frac{(\mathbf u_l^{\rm tx})^{\rm T}\mathbf x_n+
          (\mathbf u_l^{\rm rx})^{\rm T}\mathbf y_m}{c_0},
 \label{eq:pw_spatial_delay}
\end{equation}
where $c_0$ is the speed of light in m/s.

Under this plane-wave approximation, the contribution of ray $l$ is
\begin{equation}
 \mathbf H_l(f)=e^{-j2\pi f\tau_l}
 \mathbf G_{\rm rx}(f,\boldsymbol\Omega_l^{\rm rx})
 \mathbf P_l
 \mathbf G_{\rm tx}^{\rm T}(f,\boldsymbol\Omega_l^{\rm tx}).
 \label{eq:3gpp_path_component}
\end{equation}
Here, $\tau_l$ is the ray delay between the array centers, and $\boldsymbol\Omega_l^{\rm tx}$ and $\boldsymbol\Omega_l^{\rm rx}$ contain the zenith and azimuth angles of departure and arrival. The matrices $\mathbf G_{\rm tx}\in\mathbb C^{N\times2}$ and $\mathbf G_{\rm rx}\in\mathbb C^{M\times2}$ contain the polarized element patterns and the plane-wave spatial phases, and $\mathbf P_l\in\mathbb C^{2\times2}$ specifies the ray amplitude, cross-polarization ratio, and initial phases. The path gains and LoS/NLoS power split, are retained from the reference 3GPP model.

\subsection{Release~19 Spatial Delay Reference}
In 3GPP TR~38.901~\cite{3gppR19}, additional components are provided for the modeling of large bandwidth and NF propagation effects. However, they are treated independently and it remains unclear how they should be combined. The wideband modeling extension is applied when $B>c_0/D$, where $B$ is the bandwidth and $D$ is the maximum antenna aperture. In this clause, the spatial phase across the band is evaluated with the frequency-dependent wavelength $\lambda(f)=c_0/f$. The antenna-pair delay is obtained by projecting each element offset onto the ray direction, as in~\eqref{eq:pw_spatial_delay}. This formulation explicitly assumes plane-wave propagation, therefore, it does not account for the spherical wave modeling required to capture for NF effects.

Spherical-wave geometry is introduced in Clause~7.6.13. 
The NF extension, instead, introduces the modeling of spherical-wave propagation. 
For NLoS rays, separate Tx and Rx phase corrections, each defined by an effective curvature radius with respect to the first and last bounce scatterers, are applied. For LoS, the direct antenna-pair distance is used to derive the corresponding phase components. In both equations, however, the phase is expressed in terms of the carrier wavelength $\lambda_0=c_0/f_c$, and no instruction is given to evaluate these spherical terms with $\lambda(f)$ on each subcarrier. In the proposed model, the carrier phase and its slope across the band are set by the same mechanism-dependent delay $T_{l,mn}$ in~\eqref {eq:relative_delay}.

For the wideband comparison, the Release~19 NLoS terminal distance corrections are divided by $c_0$ and summed, which gives the spatial delay $\Delta\tau^{19}$ relative to the array centers. Its phase is evaluated as $-2\pi f\Delta\tau^{19}$ at every frequency, and this implementation is referred to as the \emph{Release~19 delay reference}. It is one implementation permitted by the standard, in which each correction is a frequency-independent path-length change; the carrier-fixed alternative is evaluated in Section~\ref{sec:carrier_fixed}. Because the proposed model and the delay reference apply the same frequency scaling, the two differ only in their spatial-delay geometry.

\subsection{Antenna-Pair Delays and Timing Reference}
For each ray $l$, the reference length between the two array centers is denoted by $r_l$, and the modeled length between Tx element $n$ and Rx element $m$ by $D_{mn,l}$. For LoS and for scattering through a fixed point, $D_{mn,l}$ is the physical propagation distance. For a specular ray, it is the distance from the virtual Tx element to the Rx element. For a statistically scattered ray, it is the equivalent length $r_l+c_0\Delta\tau^{\rm sph}_{mn,l}(a_l^{\rm eff},b_l^{\rm eff})$ implied by the separate terminal corrections in~\eqref{eq:terminal_spherical_delay}. In every case, the length change $D_{mn,l}-r_l$ is added to the reference delay as
\begin{equation}
 T_{l,mn}=\tau_l+\frac{D_{mn,l}-r_l}{c_0}.
 \label{eq:relative_delay}
\end{equation}
At the array centers, $D_{mn,l}=r_l$, so the reference delay is recovered. With a common timing reference $t_{\rm ref}$ for all rays of a link, the delays and the corresponding geometric or effective lengths are related by
\begin{equation}
 \tau_l=\frac{r_l}{c_0}-t_{\rm ref},
 \qquad T_{l,mn}=\frac{D_{mn,l}}{c_0}-t_{\rm ref}.
 \label{eq:common_timing}
\end{equation}

The reference delay and the endpoint directions of each ray are the same for all antenna pairs, and $D_{mn,l}$ follows from the mechanism-dependent geometry of Section~\ref{nf-extension}. The frequency-domain contribution of each ray is then
\begin{equation}
 \mathbf H_l(f)=\mathbf A_l(f)\odot\exp(-j2\pi f\mathbf T_l),
 \qquad \mathbf T_l=[T_{l,mn}],
 \label{eq:geometric_path_component}
\end{equation}
where the exponential is evaluated element-wise and $\odot$ denotes element-wise multiplication. The ray gain and the element field coefficients defined in Section~\ref{sec:synthesis}, but not the plane-wave spatial phase in~\eqref {eq:3gpp_path_component}, are contained in $\mathbf A_l(f)$; the propagation phase is therefore applied only once through $\mathbf T_l$.
\section{Propagation Distances for Near-Field Paths}
\label{nf-extension}
The NLoS rays are divided into disjoint specular and scattered sets $\mathcal L_{\rm r}$ and $\mathcal L_{\rm s}$, of sizes $L_r$ and $L_s$, with $L_r+L_s=L$, so that
\begin{equation}
 \mathbf H(f)=\mathbf H_0(f)+\mathbf H_r(f)+\mathbf H_s(f),
 \label{eq:pure_path_decomposition}
\end{equation}
where $\mathbf H_r=\sum_{l\in\mathcal L_{\rm r}}\mathbf H_l$ and $\mathbf H_s=\sum_{l\in\mathcal L_{\rm s}}\mathbf H_l$. One representative ray from each of the $k_1$ strongest NLoS clusters is assigned to the specular set, with $k_1$ taken from Table~7.6-13-1 of TR~38.901~\cite{3gppR19}. In Release~19, these are the rays whose curvature radius at both terminals is the full ray length. This assignment by power is a modeling assumption, because Release~19 does not label rays by propagation mechanism. The remaining rays are treated as scattered and keep the Release~19 curvature radii in~\eqref{eq:scattered_radius_generation}.
\subsection{Line-of-Sight Path}
For the LoS ray, the path length of each antenna pair is the direct distance between its two elements, and the distance between the array centers is the reference length:
\begin{equation}
 \begin{aligned}
 D_{mn,0}&=\|\mathbf d_m^{\rm rx}-\mathbf d_n^{\rm tx}\|,~
 r_0=\|\mathbf d^{\rm rx}-\mathbf d^{\rm tx}\|,\\
 T_{0,mn}&=\tau_0+(D_{mn,0}-r_0)/c_0,
 \end{aligned}
 \label{eq:H0_nf}
\end{equation}
where $\tau_0$ is the LoS delay between the array centers. The full antenna-pair distance exactly preserves the spherical wavefront, as in the LoS carrier phase of Clause~7.6.13~\cite{3gppR19}, and we extend the same distance to every frequency in the band by substituting $T_{0,mn}$ into~\eqref{eq:geometric_path_component}.
\subsection{Specular Non-Line-of-Sight Paths}
\label{subsec:specular_paths}
For each specular ray $l\in\mathcal L_{\rm r}$, a virtual Tx array is constructed from the Release~19 reference delay and the departure and arrival directions alone, as proposed in~\cite{11362990}. Unlike in the Release~19 corrections, no curvature radius is assigned to either terminal. Instead, as in the image method, the reflected path is replaced by a straight path of the same length, the absolute reference path length $r_l=c_0(\tau_l+t_{\rm ref})>0$, from a virtual copy of the Tx array. The virtual array is fixed by two conditions: its center is placed at distance $r_l$ from the Rx array center along the arrival direction, and the array is rotated so that the departure direction is turned into the direction of the straight path toward the Rx array:
\begin{equation}
 \begin{aligned}
 \mathbf d_l^{\rm vtx}&=\mathbf d^{\rm rx}+r_l\mathbf u_l^{\rm rx},~
 \mathbf Q_l^{\rm T}\mathbf Q_l=\mathbf I_3,~
 \mathbf Q_l\mathbf u_l^{\rm tx}=-\mathbf u_l^{\rm rx}.
 \end{aligned}
 \label{eq:specular_centroid}
\end{equation}
Because $\mathbf Q_l$ is orthogonal, all distances within the Tx array are preserved, and the prescribed angles at the two array centers are reproduced. However, these conditions fix the orientation only up to a rotation about the straight path, called the roll, and a mirror reversal, which changes the handedness of the array. As in~\cite{11362990}, both are fixed by the half-turn
\begin{equation}
 \mathbf Q_l=2\mathbf a_l\mathbf a_l^{\rm T}-\mathbf I_3,\qquad
 \mathbf a_l=\frac{\mathbf u_l^{\rm tx}-\mathbf u_l^{\rm rx}}{\|\mathbf u_l^{\rm tx}-\mathbf u_l^{\rm rx}\|},
 \label{eq:general_orientation}
\end{equation}
about the bisector $\mathbf a_l$ of the departure and reversed arrival directions, so only the Release~19 delay and directions are required.

The same construction also covers higher-order reflections. By every planar reflection, and hence by every sequence of $K_l$ reflections, the Tx array is mapped onto an image in which all distances within the array are preserved. The unfolded path of a $K_l$-fold reflection has length $r_l$, ends at the Rx array center along the arrival direction, and starts along the image of the departure direction. Therefore,~\eqref{eq:specular_centroid} is satisfied by the image for every $K_l$: its center coincides with that of the virtual array, and its orientation can differ from~\eqref{eq:general_orientation} only in the roll and, for an odd number of reflections, in the handedness. Neither difference changes the distance between an element of one array and the center of the other. Consequently, the delay, both directions, and the wavefront curvature at each terminal are reproduced exactly for every reflection order.

Only the joint Tx--Rx term of Section~\ref{subsec:joint_delay} depends on the roll and the handedness, which are set by the arrangement of the reflecting surfaces rather than by the far-field parameters. For example, the half-turn~\eqref{eq:general_orientation} is the image of a double reflection in a right-angle corner whose edge is parallel to $\mathbf a_l$; a displacement along this edge, if needed, is added by two reflections in parallel planes normal to $\mathbf a_l$. By the Cartan--Dieudonn\'e theorem~\cite[Sec.~8.7]{gallier2011cartan}, every distance-preserving map of three-dimensional space is a composition of at most four reflections, so such a decomposition into reflections exists for every orientation that satisfies~\eqref{eq:specular_centroid}. The half-turn is therefore selected among the orientations consistent with the far-field parameters, not inferred from them; its joint term is exact for a right-angle corner but can differ for other arrangements (Section~\ref{subsec:image_verification}).

\begin{figure}[t]
\centering
\includegraphics[width=0.68\linewidth]{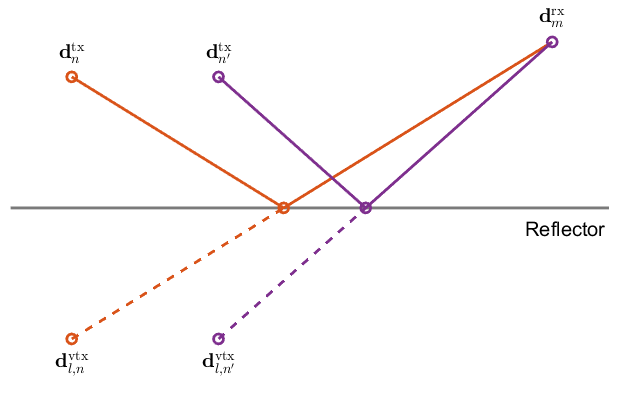}
\caption{Image principle for a planar reflection. The paths from two Tx elements to the same Rx element are reflected at different points of the surface, so the reflection point, and hence the path length, depends on both element positions. The equivalent straight paths from the virtual Tx elements are shown by the dashed lines.}
\label{fig:specular_geometry_merge}
\end{figure}

The virtual element positions and antenna-pair distances are
\begin{align}
 \mathbf d^{\rm vtx}_{l,n}
 &=\mathbf d_l^{\rm vtx}+\mathbf Q_l\mathbf x_n,~
 D_{mn,l}
 =\|\mathbf d_m^{\rm rx}-\mathbf d^{\rm vtx}_{l,n}\|.
 \label{eq:specular_distance}
\end{align}
These distances depend jointly on the Tx and Rx element positions, as illustrated in Fig.~\ref{fig:specular_geometry_merge} for a single reflection. The specular-ray delays $\mathbf T_l$ in~\eqref{eq:geometric_path_component} are then obtained by substituting them into~\eqref{eq:relative_delay}.

\subsection{Joint Dependence on the Two Arrays}
\label{subsec:joint_delay}
In the virtual-array representation, both element positions enter the same distance function, whereas a Tx-dependent and an Rx-dependent term are added by the Release~19 corrections. Such an additive representation is exact only if the antenna-pair distances can be written as $D_{mn,l}=a_{n,l}+b_{m,l}$, which holds for all considered antenna pairs if and only if
\begin{equation}
 D_{mn,l}-D_{mn',l}-D_{m'n,l}+D_{m'n',l}=0
 \label{eq:four_difference}
\end{equation}
for every $m,m',n,n'$. Every Tx-only and Rx-only contribution is canceled by this double difference, so only the joint part remains. Moreover, over a frequency interval of nonzero width, the same condition is necessary and sufficient for the phase factor of each antenna pair to separate into a product of a Tx-only and an Rx-only factor.

The unit vector from the virtual-array center toward the Rx array center is denoted by $\hat{\mathbf v}=-\mathbf u_l^{\rm rx}$. The antenna-pair distance in~\eqref{eq:specular_distance} is then expressed as
\begin{equation}
 D_{mn,l}=\|r_l\hat{\mathbf v}+\mathbf y_m-\mathbf Q_l\mathbf x_n\|,
 \label{eq:offset_image_distance}
\end{equation}
and, using~\eqref{eq:specular_centroid}, its square is exactly
\begin{equation}
 \begin{aligned}
 D_{mn,l}^{2}
 &=r_l^{2}+\|\mathbf x_n\|^{2}+\|\mathbf y_m\|^{2}\\
 &\quad-2r_l\bigl((\mathbf u_l^{\rm tx})^{\rm T}\mathbf x_n
 +(\mathbf u_l^{\rm rx})^{\rm T}\mathbf y_m\bigr)
 -2\mathbf y_m^{\rm T}\mathbf Q_l\mathbf x_n.
 \end{aligned}
 \label{eq:specular_distance_squared}
\end{equation}
The terms linear in the offsets are fixed by the reference length and the endpoint directions, whereas the last term couples the Tx and Rx offsets through the image orientation. This coupling is retained in the virtual-array distance but omitted by separate terminal corrections in V19.5.0.

The leading effect of the coupling on the delay is obtained by expanding~\eqref{eq:offset_image_distance} for offsets that are small compared with the path length. With the projection onto the plane transverse to the reference ray denoted by $\mathbf P_\perp=\mathbf I_3-\hat{\mathbf v}\hat{\mathbf v}^{\rm T}$ and $h_{mn}=\|\mathbf x_n\|+\|\mathbf y_m\|\ll r_l$,
\begin{equation}
 \begin{aligned}
 D_{mn,l}-r_l
 &=-\bigl((\mathbf u_l^{\rm tx})^{\rm T}\mathbf x_n
 +(\mathbf u_l^{\rm rx})^{\rm T}\mathbf y_m\bigr)\\
 &\quad+\frac{\|\mathbf P_\perp\mathbf Q_l\mathbf x_n\|^2
 +\|\mathbf P_\perp\mathbf y_m\|^2}{2r_l}\\
 &\quad-\frac{\mathbf y_m^{\rm T}\mathbf P_\perp\mathbf Q_l\mathbf x_n}{r_l}
 +O(h_{mn}^{3}/r_l^{2}).
 \end{aligned}
 \label{eq:second_order_distance}
\end{equation}
The plane-wave delay in~\eqref{eq:pw_spatial_delay} is reproduced by the first-order term. The second-order terms form the Fresnel term $\|\mathbf P_\perp(\mathbf y_m-\mathbf Q_l\mathbf x_n)\|^2/(2r_l)$, that is, the squared transverse separation between the virtual Tx element and the Rx element divided by twice the path length. When this square is expanded, the separate Tx and Rx curvature terms are obtained together with the joint term
\begin{equation}
 -\frac{\mathbf y_m^{\rm T}(\mathbf I_3-\hat{\mathbf v}\hat{\mathbf v}^{\rm T})
 \mathbf Q_l\mathbf x_n}{r_l}.
 \label{eq:mixed_term}
\end{equation}
The joint term is proportional to the inner product of the transverse Tx and Rx displacements. It therefore grows with both apertures, decreases with path length, and vanishes when the two displacements are orthogonal. For uniform linear arrays (ULAs), it is proportional to $\cos\theta_l$, where $\theta_l$ is the angle between the Rx array axis and the virtual Tx array axis, both projected onto the plane transverse to the path; a change of roll changes only $\theta_l$. Because the Tx displacement enters through $\mathbf Q_l$, the joint term depends on the roll and handedness of the image, whereas the two curvature terms do not. Separate terminal corrections reproduce the curvature terms but omit the joint term, and the plane-wave model neglects all three.

The error of separate terminal corrections is isolated by adding the exact distances obtained when only one of the two elements is moved away from its array center,
\begin{equation}
 D_{mn,l}^{\rm add}=D_{m0,l}+D_{0n,l}-r_l,
 \label{eq:specular_additive}
\end{equation}
where index $0$ denotes the array center, which need not coincide with an element. The corresponding distance and phase errors are
\begin{equation}
 \delta D_{mn,l}=D_{mn,l}-D_{mn,l}^{\rm add},
 ~\delta\phi_{mn,l}(f)=-\frac{2\pi f}{c_0}\delta D_{mn,l}.
 \label{eq:specular_residual}
\end{equation}
The error vanishes whenever either element lies at its array center; it is therefore caused by the joint dependence on both offsets, not by the individual spherical corrections. For the $k_1$ strongest rays, the Release~19 delay reference reduces to~\eqref{eq:specular_additive} when both curvature radii equal the full reference length and the endpoint directions are the same. Even under these ideal conditions, a joint error can therefore remain, and unequal curvature radii add further error.

\begin{proposition}[Additive-delay error]
\label{prop:additive_bound}
The half-apertures are defined as $A_{\rm tx}=\max_n\|\mathbf x_n\|$ and
$A_{\rm rx}=\max_m\|\mathbf y_m\|$. For the virtual-array
distance in~\eqref{eq:offset_image_distance} with any
orthogonal $\mathbf Q_l$, i.e., for every reflection order, roll,
and handedness, if
$r_l>A_{\rm tx}+A_{\rm rx}$, the error of the additive
approximation is bounded as
\begin{equation}
 \begin{aligned}
 |\delta D_{mn,l}|
 &\leq\frac{\|\mathbf x_n\|\,\|\mathbf y_m\|}
 {r_l-\|\mathbf x_n\|-\|\mathbf y_m\|}
 \leq\frac{A_{\rm tx}A_{\rm rx}}{r_l-A_{\rm tx}-A_{\rm rx}}.
 \end{aligned}
 \label{eq:additive_distance_bound}
\end{equation}
Consequently, for $f\in[f_c-B/2,f_c+B/2]$ with
$f_c>B/2$, the phase error is bounded as
$|\delta\phi_{mn,l}(f)|\leq\epsilon_\phi$
for every antenna pair whenever
\begin{equation}
 \frac{2\pi(f_c+B/2)}{c_0}
 \frac{A_{\rm tx}A_{\rm rx}}{r_l-A_{\rm tx}-A_{\rm rx}}
 \leq\epsilon_\phi.
 \label{eq:additive_phase_criterion}
\end{equation}
\end{proposition}

The bound is proved in Appendix~\ref{app:additive_bound}. Physically, the additive approximation is accurate when the product of the Tx and Rx half-apertures, divided by the path length, is small compared with the wavelength at the upper band edge. Whereas the bound holds for every reflection order and orientation, the orientation dependence of the leading error is given by~\eqref{eq:mixed_term}.
\subsection{Scattered Rays}
\label{subsec:scattering_extension}
For each scattered ray $l\in\mathcal L_{\rm s}$, the Release~19 ray parameters are retained, and the absolute reference length $r_l=c_0(\tau_l+t_{\rm ref})$ is obtained with the link distance and delay offsets of Clause~7.6.13~\cite{3gppR19}. When curvature is enabled at both terminals, the effective curvature radii at the TRP and the UT are
\begin{equation}
 \begin{aligned}
 \rho_l^{\rm TRP}&=Z_l r_l,\qquad
 \rho_l^{\rm UT}=(1-Z_l)r_l,
 \end{aligned}
 \label{eq:scattered_radius_generation}
\end{equation}
where $Z_l\sim\operatorname{Beta}(\alpha,\beta)$ with scenario-specific Release~19 parameters. In the downlink, the Tx and Rx radii are $a_l^{\rm eff}=\rho_l^{\rm TRP}$ and $b_l^{\rm eff}=\rho_l^{\rm UT}$; in the uplink, they are swapped so that $Z_l$ remains associated with the TRP. The sampled radii are common to all antenna pairs of the ray.

For positive terminal radii $a$ and $b$, the spherical spatial delay is
\begin{equation}
 \begin{aligned}
 \Delta\tau^{\rm sph}_{mn,l}(a,b)
 &=\frac{\|a\mathbf u_l^{\rm tx}-\mathbf x_n\|-a}{c_0}
 +\frac{\|b\mathbf u_l^{\rm rx}-\mathbf y_m\|-b}{c_0},
 \end{aligned}
 \label{eq:terminal_spherical_delay}
\end{equation}
and the delay of each scattered ray is
\begin{equation}
 T_{l,mn}=\tau_l+
 \Delta\tau^{\rm sph}_{mn,l}(a_l^{\rm eff},b_l^{\rm eff}).
 \label{eq:tauscat_excess}
\end{equation}
The two corrections are added because each depends only on the displacement of its own element. At the carrier, the resulting phase equals the Release~19 spherical-wave expression for the same radii and directions; across the band, it is extended by using the corrections as propagation delays in~\eqref{eq:geometric_path_component}.

The effective curvature centers of the two terminals are
\begin{equation}
 \begin{aligned}
 \mathbf q_l^{\rm tx}
 &=\mathbf d^{\rm tx}
   +a_l^{\rm eff}\mathbf u_l^{\rm tx},~
 \mathbf q_l^{\rm rx}
 =\mathbf d^{\rm rx}
   +b_l^{\rm eff}\mathbf u_l^{\rm rx}.
 \end{aligned}
 \label{eq:effective_source_locations}
\end{equation}
Each center sets the wavefront curvature at its own terminal without specifying the intermediate interactions. Although $r_l$ is the sum of the two radii, the two centers need not coincide, so a statistically scattered ray is not represented by a single physical scattering point.
\subsubsection{Single scattering point}
\label{subsec:strict_single_bounce_scat}
A single-scattering-point model is obtained when both curvature centers coincide at a common point $\mathbf s_l$ that is consistent with the reference length and both directions. The terminal distances $a_l$ and $b_l$ then satisfy
\begin{equation}
 \begin{aligned}
 \mathbf s_l
 &=\mathbf d^{\rm tx}+a_l\mathbf u_l^{\rm tx}=\mathbf d^{\rm rx}+b_l\mathbf u_l^{\rm rx},~r_l=a_l+b_l,~ a_l,b_l>0.
 \end{aligned}
 \label{eq:single_scatter_geometry}
\end{equation}
With $a_l^{\rm eff}=a_l$ and $b_l^{\rm eff}=b_l$, both curvature centers in~\eqref{eq:effective_source_locations} lie at $\mathbf s_l$, and the antenna-pair distance and delay are
\begin{equation}
 \begin{aligned}
 D_{mn,l}
 &=\|\mathbf d_n^{\rm tx}-\mathbf s_l\|
   +\|\mathbf d_m^{\rm rx}-\mathbf s_l\|,\\
 T_{l,mn}
 &=\tau_l+\frac{D_{mn,l}-r_l}{c_0}=\tau_l+\Delta\tau^{\rm sph}_{mn,l}(a_l,b_l).
 \end{aligned}
 \label{eq:dscat_exact}
\end{equation}
The additive terminal-delay expression is therefore exact for propagation through a fixed scatterer, because the scattering point, unlike a specular reflection point, does not move when the antenna elements move.

Such a point is fixed by the reference length and one endpoint direction. With $\mathbf d=\mathbf d^{\rm rx}-\mathbf d^{\rm tx}$ and $\mathbf s_l=\mathbf d^{\rm tx}+a_l\mathbf u_l^{\rm tx}$, consistency with the reference length requires $a_l+\|\mathbf d-a_l\mathbf u_l^{\rm tx}\|=r_l$, whose unique positive solution in the nondegenerate NLoS case $r_l>\|\mathbf d\|$ is
\begin{equation}
 a_l=\frac{r_l^2-\|\mathbf d\|^2}
 {2(r_l-\mathbf d^{\rm T}\mathbf u_l^{\rm tx})},
 \qquad b_l=r_l-a_l.
 \label{eq:a_ls_single_bounce}
\end{equation}
The arrival direction implied by this point, $(\mathbf s_l-\mathbf d^{\rm rx})/b_l$, must then agree with the prescribed arrival direction. An exact single-point representation is therefore possible only when the reference delay and both directions are mutually consistent; in that case, the terminal fraction $a_l/r_l$ is set by the geometry rather than sampled.

In the Release~19 delay reference, the separate terminal corrections~\eqref{eq:terminal_spherical_delay} are applied to every NLoS ray, with $a_l^{\rm eff}=b_l^{\rm eff}=r_l$ for the representative rays of the $k_1$ strongest clusters when curvature is enabled at both terminals, and with~\eqref{eq:scattered_radius_generation} for the remaining rays. The scattered-ray responses are therefore identical in the two models, which differ only in the specular rays.
\section{Channel Synthesis}
\label{sec:synthesis}
In this section, the antenna-pair delays of Section~\ref{nf-extension} are combined with the element patterns and the prescribed polarimetric coefficients to form the wideband channel.
\subsection{Element Directions and Field Coefficients}
The element patterns of an antenna pair are evaluated at its local departure and arrival directions, $\mathbf u^{\rm tx}_{mn,l}=-\nabla_{\mathbf d_n^{\rm tx}}D_{mn,l}$ and $\mathbf u^{\rm rx}_{mn,l}=-\nabla_{\mathbf d_m^{\rm rx}}D_{mn,l}$, with the reference ray parameters held fixed. For LoS and fixed-point scattering, these vectors point along the physical path segments. For a specular ray, they point along the line between the virtual Tx element and the Rx element, so both the delay and the local directions are set by the image geometry. For scattered rays, they point toward the effective curvature centers in~\eqref{eq:effective_source_locations}. With the Tx and Rx element field vectors $\mathbf F_{{\rm tx},mn,l}(f)$ and $\mathbf F_{{\rm rx},mn,l}(f)$ expressed in polarization bases consistent with $\mathbf P_l$, the antenna-pair field coefficient is $A_{mn,l}(f)=\mathbf F_{{\rm rx},mn,l}^{\rm T}(f)\,\mathbf P_l\,\mathbf F_{{\rm tx},mn,l}(f)$, with $\mathbf P_l$ the same for all antenna pairs. In the numerical comparisons, fixed scalar field coefficients are used to isolate the effect of the delay models. Element-level power variation can be added through the spatial-nonstationarity model of Clause~7.6.14~\cite{3gppR19}.
\subsection{Wideband Propagation Phase}
\label{sec:wideband_phase}
For nondispersive propagation, the unwrapped phase in~\eqref{eq:geometric_path_component} has a slope of $-2\pi T_{l,mn}$ rad/Hz. Consequently, for an antenna pair whose path length differs from the reference length by $\Delta d$, an additional spatial phase of $-2\pi\nu\Delta d/c_0$ accumulates between $f_c$ and $f_c+\nu$. This variation is not captured by a spatial correction applied only at the carrier, and it causes the beam split of fixed NF beams analyzed in~\cite{cui2024wideband}. Any frequency dependence of the reflection or scattering coefficients can be included in $\mathbf A_l(f)$.
\subsection{Computational Complexity}
\label{sec:complexity}
The coupled description of specular rays changes the structure, and hence the cost, of the channel computation. A ray with separable delays, $T_{l,mn}=\tau_l+\Delta\tau^{\rm tx}_{l,n}+\Delta\tau^{\rm rx}_{l,m}$, is described by $M+N$ delays; when its field coefficients also factorize over the two arrays, its channel at each frequency is the outer product of an Rx vector and a Tx vector. By contrast, a full $M\times N$ delay matrix is required for the LoS ray and for each specular ray.

For each specular ray, the virtual array is computed once in closed form from~\eqref{eq:general_orientation}. Its antenna-pair distances then require $O(MN)$ operations and storage, as for LoS, compared with $O(M+N)$ for the terminal delays of a scattered ray. The full channel at $K_{\rm sc}$ frequencies requires $O(K_{\rm sc}MN)$ operations per ray in either case. However, the beamformed channel $\mathbf H(f)\mathbf f$ requires $O(K_{\rm sc}(M+N))$ operations for a separable ray but $O(K_{\rm sc}MN)$ for a coupled ray. For $L_0\in\{0,1\}$ LoS rays, $L_{\rm r}$ specular rays, and $L_{\rm s}$ scattered rays, the beamformed channel therefore requires $O\bigl(K_{\rm sc}[(L_0+L_{\rm r})MN+L_{\rm s}(M+N)]\bigr)$ operations. Because only the $k_1$ strongest rays are specular, the additional cost is comparable to that of $k_1$ additional LoS rays.
\section{Numerical Results and Discussion}
\label{sec:evaluation}
First, the effect of separate terminal delays is examined for a planar reflection of known geometry at 90~GHz. Then, the virtual-array images are compared with exact path lengths for up to three reflections. Finally, a statistical uplink at 95~GHz is studied for an urban-microcell (UMi) NLoS scenario with eight users. For given apertures, the path-length errors of the geometric examples do not depend on the carrier frequency. In the statistical study, the proposed channel and the Release~19 delay reference differ only in the antenna-pair delays of the specular rays, so the limitation of terminal-separable corrections is isolated without altering the 3GPP ray statistics. The primary bandwidth is 2~GHz, the largest supported at this carrier, because bandwidths up to 10\% of the center frequency but no larger than 2~GHz are supported by TR~38.901~\cite[Clause~4]{3gppR19}. The 10-GHz results, obtained with the ray parameters and gains held fixed across the band, are extrapolations beyond this range.
\subsection{Delay and Phase Errors for Specular Paths}
\label{subsec:phase_geometry}
The predicted and exact antenna-pair delay matrices are denoted by $\mathbf T$ and $\mathbf T^{\rm ref}$, and their root-mean-square error (RMSE) is $e_\tau=\|\mathbf T-\mathbf T^{\rm ref}\|_F/\sqrt{MN}$. The corresponding spatial phase matrices $\widehat{\mathbf S}$ and $\mathbf S$ are compared through the normalized coherence
\begin{equation}
 \gamma=\frac{|\langle\mathbf S,\widehat{\mathbf S}\rangle_F|}
 {\|\mathbf S\|_F\|\widehat{\mathbf S}\|_F}.
 \label{eq:phase_error_general}
\end{equation}
With fixed scalar element responses, a rank-one phase matrix is produced by an additive Tx--Rx delay, so its coherence with the exact phase matrix $\mathbf S$ is bounded by
\begin{equation}
 \gamma\leq\frac{\sigma_1(\mathbf S)}{\|\mathbf S\|_F},
 \label{eq:rank_one_bound}
\end{equation}
where $\sigma_1(\mathbf S)$ is the largest singular value of $\mathbf S$. The minimum additive-delay error and this bound are derived in Appendix~\ref{app:additive_fit}.

In the deterministic example, two half-wavelength-spaced ULAs at 90~GHz are connected by a reflected path with an unfolded length of $r=\sqrt{145}$~m, and both unfolded array axes are transverse to this path. Both Release~19 terminal radii are set to $r$, so the curvature at each terminal is exact and only the joint error remains.

\begin{figure*}[t]
\centering
\includegraphics[width=\linewidth]{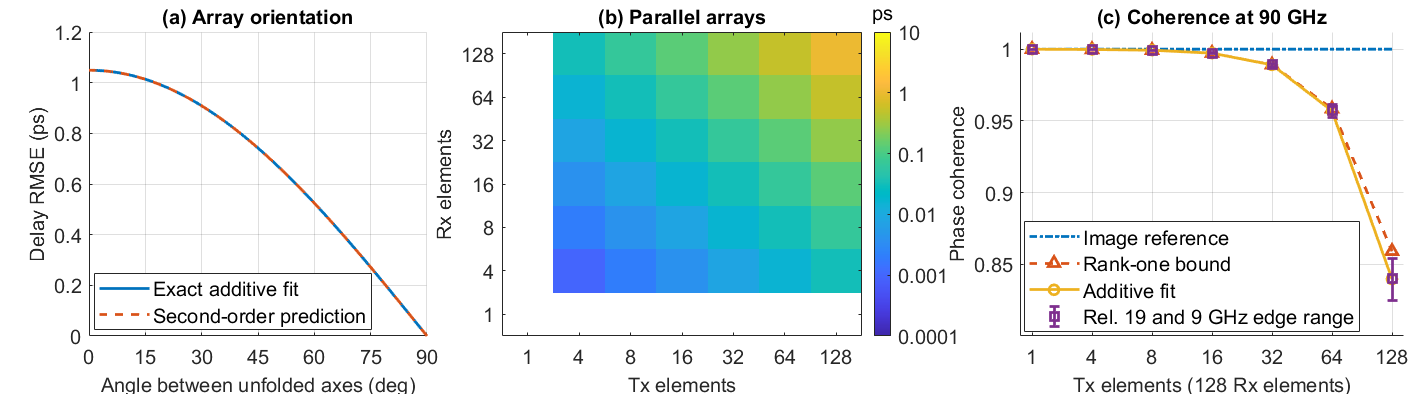}
\caption{Additive-delay error for a planar reflection at 90~GHz. (a) Minimum delay RMSE versus the angle between the unfolded axes of two 128-element arrays, with the second-order prediction from~\eqref{eq:mixed_term}. (b) Minimum delay RMSE versus the Tx and Rx array sizes for parallel axes. (c) Spatial phase coherence with 128 Rx elements; the bar marks the coherence at the edges of a 9-GHz band (10\% of the carrier, beyond the 2-GHz limit of~\cite{3gppR19}), not a confidence interval.}
\label{fig:dual_array}
\end{figure*}

In Fig.~\ref{fig:dual_array}(a), the minimum additive-delay RMSE decreases from 1.049~ps for parallel 128-element arrays to below $10^{-5}$~ps for orthogonal axes, following the cosine of the angle between them. Because the exact least-squares fit matches the second-order prediction from~\eqref{eq:mixed_term} to within $5\times10^{-5}$~ps, the nonadditive delay is almost entirely the joint term. It is therefore set by the image orientation, through $\cos\theta_l$.

For parallel axes, the error in Fig.~\ref{fig:dual_array}(b) is zero when either array has a single element and grows with both array sizes. With 128 Rx elements, it doubles with each doubling of the Tx array, from 0.032~ps with four Tx elements to 1.049~ps with 128 (a carrier-phase RMSE of about 0.59~rad), as expected from a joint term proportional to the product of the two apertures. In Fig.~\ref{fig:dual_array}(c), the spatial phase coherence remains close to unity up to 32 Tx elements (0.989) but decreases to 0.840 for the Release~19 delay reference with 128 Tx elements, the value of the best additive fit to three decimals. Moreover, the rank-one bound of 0.859 shows that the joint phase of this reflection cannot be represented by any additive delay model, even if each Tx and Rx element is also given its own complex gain. The coherence is lower, 0.825, at the upper band edge, where the same path-length error produces a larger phase error. The limitation is thus structural and does not depend on the choice of curvature radii.
\subsection{Verification of the Virtual-Array Image}
\label{subsec:image_verification}
The virtual array of~\eqref{eq:general_orientation} is compared at 90~GHz with exact path lengths between a $32\times32$ half-wavelength uniform planar array (UPA) at the Tx and a $5\times5$ Rx grid, for five arrangements of up to three planar reflections: a right-angle corner, a single wall, two planes at $60^\circ$, two parallel walls followed by the ground, and a wall, a tilted facade, and the ground. In every case, the distances from either array center are exact, and for the right-angle corner, all antenna-pair path lengths are reproduced. In the other four arrangements, the RMS value of the joint term is reproduced to within 1.2\%. However, its pattern over the antenna pairs is reversed for the single wall and the $60^\circ$ pair, with correlation coefficients of $-0.80$ and $-0.99$, and only weakly correlated for the two three-reflection arrangements ($+0.35$ and $+0.27$). For these arrays, the RMS value changes by at most about 25\% over the roll, so it is a weaker test of orientation than the pattern; moreover, the RMS value is largest at the exact orientation in all five arrangements. The strength of the joint term is therefore retained, but, in general, neither its sign nor its pattern.

\begin{figure}[t]
\centering
\includegraphics[width=\linewidth]{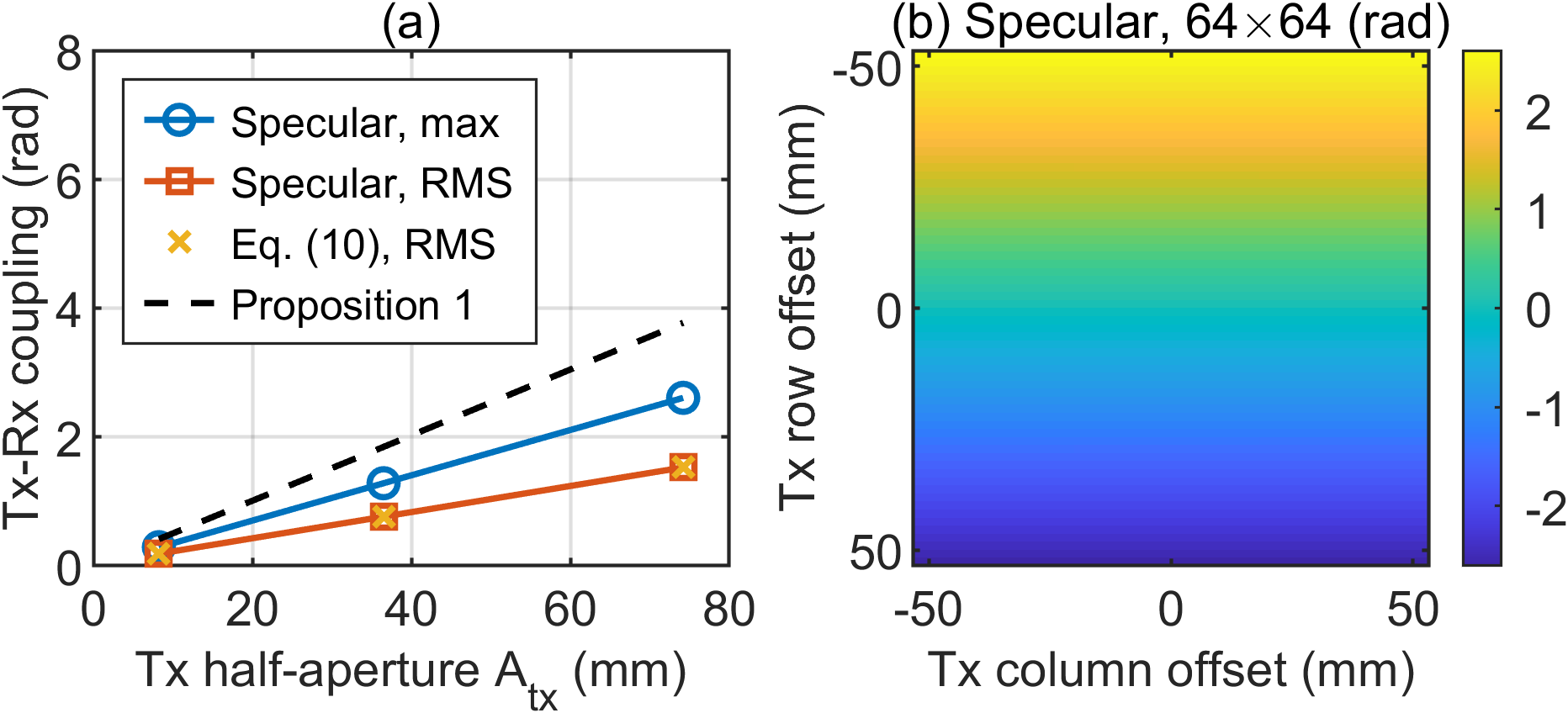}
\caption{Tx--Rx coupling~\eqref{eq:four_difference}, with the Tx array center as $n'$, for one planar reflection at 90~GHz and two Rx positions 0.187~m apart. (a) Maximum and RMS coupling of the two-leg specular paths for $8\times8$, $32\times32$, and $64\times64$ half-wavelength Tx arrays, together with the RMS coupling of~\eqref{eq:general_orientation} and the sum of the bounds of Proposition~\ref{prop:additive_bound} for the two Rx positions, each 0.093~m from their midpoint. (b) Specular coupling across the $64\times64$ Tx array. The exact mirror image reproduces the two-leg path lengths to within $3.4\times10^{-12}$~rad.}
\label{fig:single_plane_coupling}
\end{figure}

The joint term itself is isolated in Fig.~\ref{fig:single_plane_coupling} for one planar reflection with a reference path length of 7.09~m. Two Rx positions 112 half-wavelengths (0.187~m) apart, comparable to the aperture of the 112-element user-equipment (UE) arrays in Section~\ref{subsec:spectral_efficiency_analysis}, are treated as two elements of one Rx array with a common reference ray. The maximum coupling of the two-leg specular paths grows linearly with the Tx aperture, reaching 2.61~rad for a $64\times64$ array, and remains below the bound in Proposition~\ref{prop:additive_bound} (3.77~rad). Across the Tx array, it is a linear phase ramp in the direction of the Rx displacement, with a slope that agrees with~\eqref{eq:mixed_term} to within 0.02\%. Physically, the Rx displacement thus tilts the departure direction by the ratio of this displacement to the path length. The coupling vanishes for a fixed scattering point and for the Release~19 delay reference, which are separable by construction, and the virtual array of~\eqref{eq:general_orientation} reproduces its magnitude but with the opposite sign, as expected from the handedness of a single reflection.

\subsection{Wideband Multiuser Uplink at 95 GHz}
\label{subsec:spectral_efficiency_analysis}
\subsubsection{Statistical Parameters and Receiver}
The statistical study follows the UMi NLoS parameter distributions of TR~38.901~\cite{3gppR19}, with the settings listed in Table~\ref{tab:uplink_simulation_parameters}. In this uplink, each UE is the Tx and the base station (BS) is the Rx, so $M$ and $N$ are the numbers of BS and UE elements. The largest BS array has an aperture of about 6.46~m and a Fraunhofer distance~\cite{selvan2017fraunhofer} above 26~km, so the 100-m links lie deep within its radiative near field.

\begin{table}[t]
\caption{Simulation parameters for the 95-GHz UMi NLoS uplink.}
\label{tab:uplink_simulation_parameters}
\centering\footnotesize
\setlength{\tabcolsep}{3pt}
\renewcommand{\arraystretch}{1.07}
\begin{tabularx}{\columnwidth}{@{}>{\raggedright\arraybackslash}p{.25\columnwidth}>{\raggedright\arraybackslash}X@{}}
\toprule
Parameter & Setting\\
\midrule
Scenario & UMi NLoS, $f_c=95$~GHz, eight UEs at 100~m three-dimensional distance, $h_{\rm BS}=10$~m and $h_{\rm UE}=1.5$~m\\
Arrays ($M\times N$) & Half-wavelength ULAs; $\{512,1024,2048,4096\}\times112$, $\{2048,4096\}\times\{20,28,160\}$, $4096\times1$\\
UE orientations & Four azimuth centers at $-16^\circ,-4^\circ,6^\circ,17^\circ$ with Gaussian offsets, uniformly distributed UE-array yaw in $[-30^\circ,30^\circ]$\\
NLoS rays & 19 nominal cluster centers, one representative ray per retained center, two strongest specular\\
Scattered rays & Release~19 effective radii with $Z_l\sim\operatorname{Beta}(1.53,1.42)$ at the TRP and a complementary fraction at the UT\\
Bandwidth & Carrier, 2~GHz (65 tones), 10~GHz (321 tones, extrapolation)\\
Receiver and SNR & Carrier-focused UE beam, BS LMMSE combining, common 10-dB SNR or aperture-scaled SNR in~\eqref{eq:deployment_snr_scaling}\\
Lower SNR & Aperture-scaled at fixed UE power and noise density: $-1.93$~dB (2~GHz) or $-8.92$~dB (10~GHz and carrier) at $2048\times28$\\
Drops and fields & 65 paired drops, fixed isotropic scalar responses, full aperture visibility, orientation~\eqref{eq:general_orientation} (uniform roll for comparison)\\
\bottomrule
\end{tabularx}
\end{table}

A fixed unit-norm beam is applied by each UE; it is matched at the carrier to the strongest specular ray of that UE, as received at the BS array center. Because the joint distance and the additive distance with radii $r_l$ coincide when the BS offset is zero, this beam is the same in both models. The beam weights are frequency-independent, whereas the channel phases vary across the band. At the BS, frequency-dependent linear minimum mean-square error (LMMSE) combining is applied~\cite{bjornson2017massive}. Each $M\times N$ channel is normalized by $1/\sqrt{MN}$, and the effective SNR is then either fixed at 10~dB or scaled with the number of antenna pairs as
\begin{equation}
 \rho_{M,N}=\rho_{\rm ref}\frac{MN}{2048\cdot28},
 \qquad 10\log_{10}\rho_{\rm ref}=10\ \mathrm{dB},
 \label{eq:deployment_snr_scaling}
\end{equation}
which restores the nominal array gain relative to the $2048\times28$ reference layout. These SNR settings are controlled normalizations, not link budgets.
\begin{figure*}[t]
\centering
\includegraphics[width=0.7\linewidth]{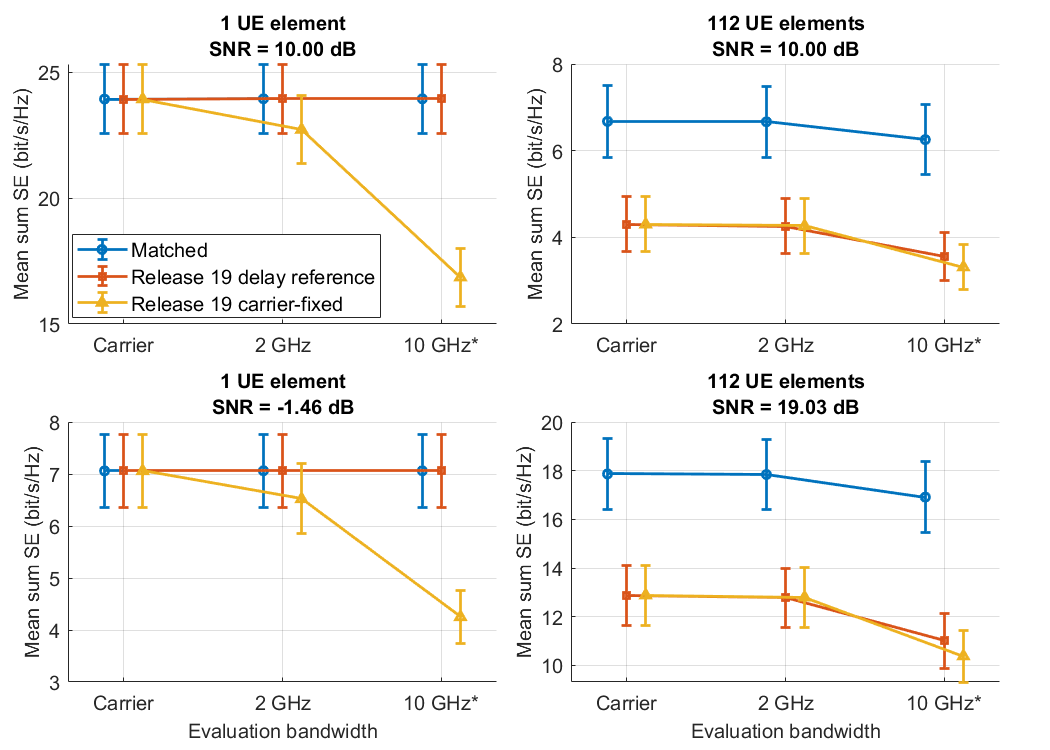}
\caption{Mean uplink sum spectral efficiency at 95~GHz and 100~m for 4096 BS elements and one or 112 UE elements, at a common 10-dB SNR (upper panels) and the aperture-scaled SNR~\eqref{eq:deployment_snr_scaling} (lower panels). The matched receiver and the receivers designed from the Release~19 delay reference and from its carrier-fixed variant are all evaluated on the proposed channel. Error bars denote 95\% confidence intervals; the 10-GHz results (*) are extrapolations.}
\label{fig:uplink_90ghz}
\end{figure*}
\subsubsection{Receiver-Model Mismatch}
\label{sec:carrier_fixed}
With $X\in\{\mathrm P,19\}$ denoting the proposed model or the Release~19 delay reference, the beamformed channel of UE $u$ is $\mathbf h_{u,X}(f)=\mathbf H_{u,X}(f)\mathbf f_u$, where $\mathbf f_u$ is the beam of UE $u$. The channels from which the BS receiver is designed are collected in
\(
 \widehat{\mathbf H}_X(f)=
 [\mathbf h_{1,X}(f),\ldots,\mathbf h_{U,X}(f)].
\)
For equal-power users and spatially white noise, the LMMSE combiner and the achieved sum spectral efficiency are
\begin{align}
\mathbf W_X
&=\widehat{\mathbf H}_X
\left(\widehat{\mathbf H}_X^{\rm H}\widehat{\mathbf H}_X+
\rho^{-1}\mathbf I_U\right)^{-1},\\
\mathcal R_X(f)
&=\sum_{u=1}^{U}\log_2\!\bigg(1+
\notag\\[-0.4ex]
&\quad
\frac{|\mathbf w_{X,u}^{\rm H}\mathbf h_{u,\rm P}|^2}
{\sum_{v\ne u}|\mathbf w_{X,u}^{\rm H}
\mathbf h_{v,\rm P}|^2+
\rho^{-1}\|\mathbf w_{X,u}\|^2}
\bigg),
\label{eq:paired_mu_se}
\end{align}
where $U=8$, the frequency argument is omitted, and $\mathbf w_{X,u}$ is the $u$th column of $\mathbf W_X$. The combiner is thus designed from model $X$, whereas the desired and interfering signals are always propagated through the proposed channel. The proposed channel is used as the evaluation channel because its specular delays retain the joint term of the exact image distances (Section~\ref{subsec:image_verification}), which separable corrections omit. With $R_X$ denoting the band average of $\mathcal R_X$, the rate lost when the receiver is designed from separable delays, called the mismatch loss, is $\Delta R_{\rm joint}=R_{\rm P}-R_{19}$. The receiver designed from the delay reference is called the Release~19-based receiver.

The separability analysis of Section~\ref{nf-extension} is confirmed in Fig.~\ref{fig:uplink_90ghz}. With a single UE element at the array center, the joint specular distance reduces to the one-terminal spherical correction of Release~19, and identical rates are achieved by the matched and Release~19-based receivers at every bandwidth. With 112 UE elements, both apertures enter the reflected path length, and over 2~GHz the Release~19-based receiver incurs a mismatch loss of 2.414~bit/s/Hz at a common 10-dB SNR and 5.064~bit/s/Hz under aperture-scaled SNR. Most of this loss is already present at the carrier (2.377 and 4.980~bit/s/Hz); it therefore comes from the omitted joint term rather than frequency scaling, which is common to both models. Over the extrapolated 10-GHz band, the loss increases to 2.692 and 5.901~bit/s/Hz and both rates decrease, consistent with the frequency-independent UE beam losing focus away from the carrier.

\begin{figure*}[t]
\centering
\includegraphics[width=0.7\linewidth]{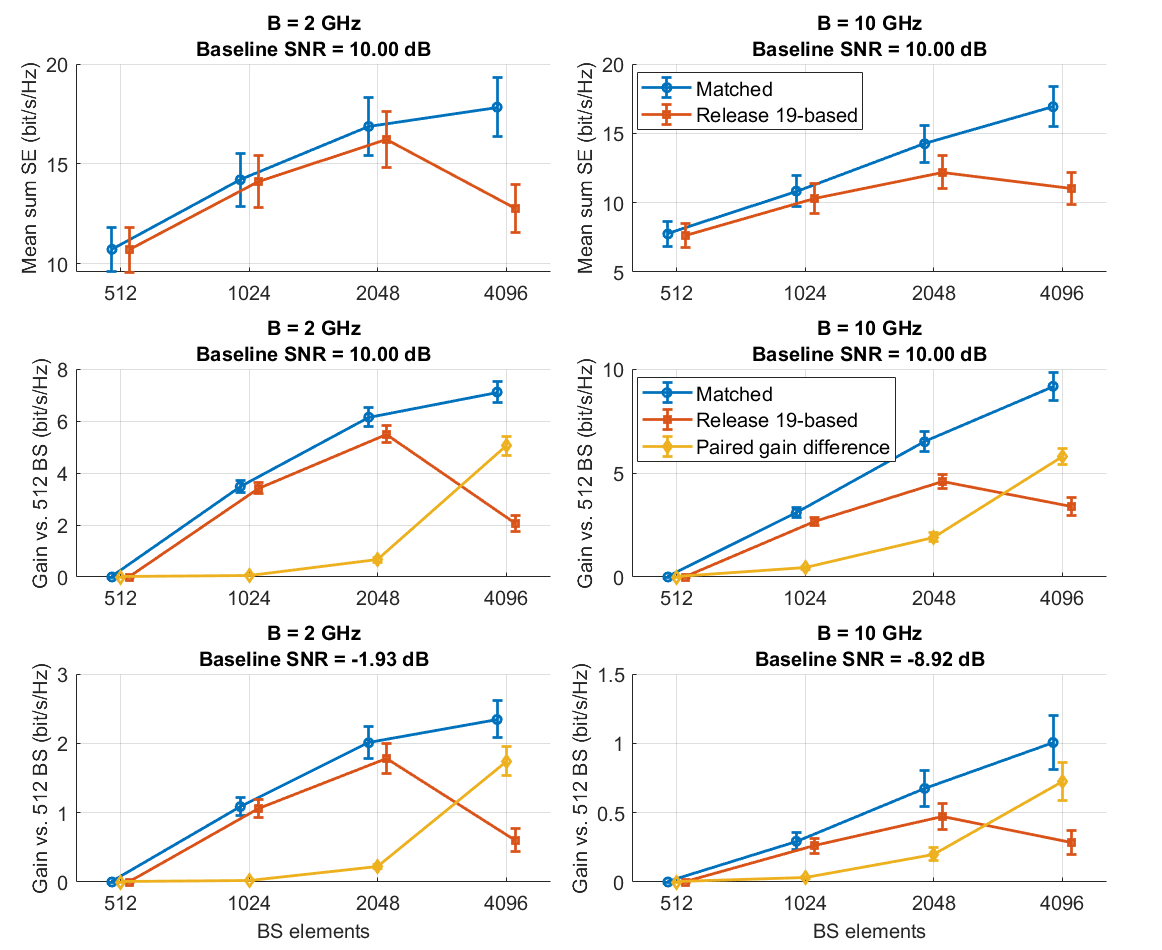}
\caption{BS-aperture dependence with 112 UE elements under aperture-scaled SNR. Rows: mean sum spectral efficiency, its gain relative to 512 BS elements, and this gain at the lower SNR of Table~\ref{tab:uplink_simulation_parameters}; columns: 2~GHz and the extrapolated 10-GHz band. The panel titles give the SNR of the 512-element baseline, and the paired gain difference is the matched minus the Release~19-based gain. Error bars denote 95\% confidence intervals.}
\label{fig:array_deployment_gain}
\end{figure*}
Because the combination of the two clauses is left open by Release~19, a second Release~19 implementation is also included in Fig.~\ref{fig:uplink_90ghz}. In this carrier-fixed implementation, the curvature corrections of every NLoS ray, scattered as well as specular, are kept as carrier phases, and only the plane-wave delay $\Delta\tau^{\rm PW}$ in~\eqref{eq:pw_spatial_delay} is scaled with frequency. Relative to the Release~19 delay reference, a phase error of $\pi B|\Delta\tau^{19}-\Delta\tau^{\rm PW}|$ is therefore incurred at the band edges. The corresponding receiver is designed in the same way and coincides with the Release~19-based receiver at the carrier. For one UE element, where no joint term is present, it incurs losses of 1.221 and 0.543~bit/s/Hz over 2~GHz at the common and aperture-scaled SNRs, and of 7.085 and 2.810~bit/s/Hz over the extrapolated 10-GHz band; these losses are positive in every drop. With 112 UE elements, by contrast, the losses of the two Release~19 implementations over 2~GHz differ by less than 0.02~bit/s/Hz at both SNR settings. Over the extrapolated 10-GHz band, the carrier-fixed implementation increases the loss from 2.692 to 2.942~bit/s/Hz and from 5.901 to 6.527~bit/s/Hz. Hence, the omitted joint term dominates the loss over 2~GHz when present, whereas the loss from carrier-only curvature corrections occurs even without it and grows with bandwidth. The delay reference is therefore the more favorable Release~19 implementation, although the choice matters little for 112 UE elements over 2~GHz.
\subsubsection{Spatial Coupling and Channel Rank}
With fixed scalar element responses, the channel matrix of a specular ray at one frequency is rank one with additive delays but generally not with the virtual-Tx distances. The departure from rank one is measured by the entropy effective rank $r_{\rm eff}=\exp(-\sum_i p_i\ln p_i)$, where $p_i=\sigma_i^2/\sum_j\sigma_j^2$ are the normalized singular-value powers~\cite{roy2007effective}.

With 112 UE elements, the effective rank of the strongest specular ray, averaged over the eight users and 65 drops, increases from 1.144 to 2.092 and 3.452 as the BS array grows from 512 to 2048 and 4096 elements, whereas its additive counterpart remains rank one. In the image representation, a reflection between two large arrays is equivalent to an NF LoS link between extended apertures, so its energy spreads over several spatial modes~\cite{do2021reconfigurable,hu2024reflected}. After UE beamforming, however, the eight-user channel matrix has numerical rank eight in both models, so the number of user dimensions is unchanged.

Instead, the mismatch lies in the direction of each user's channel vector. The normalized overlap $|\mathbf h_{u,\rm P}^{\rm H}\mathbf h_{u,19}|/(\|\mathbf h_{u,\rm P}\|\,\|\mathbf h_{u,19}\|)$ between the two vectors predicted for the same user averages 0.9996, 0.966, and 0.702 at the carrier for 512, 2048, and 4096 BS elements with 112 UE elements. At the largest aperture, the Release~19-based combiner is therefore steered toward a spatial channel that differs appreciably from the evaluation channel.

\begin{figure*}[t]
\centering
\includegraphics[width=0.7\linewidth]{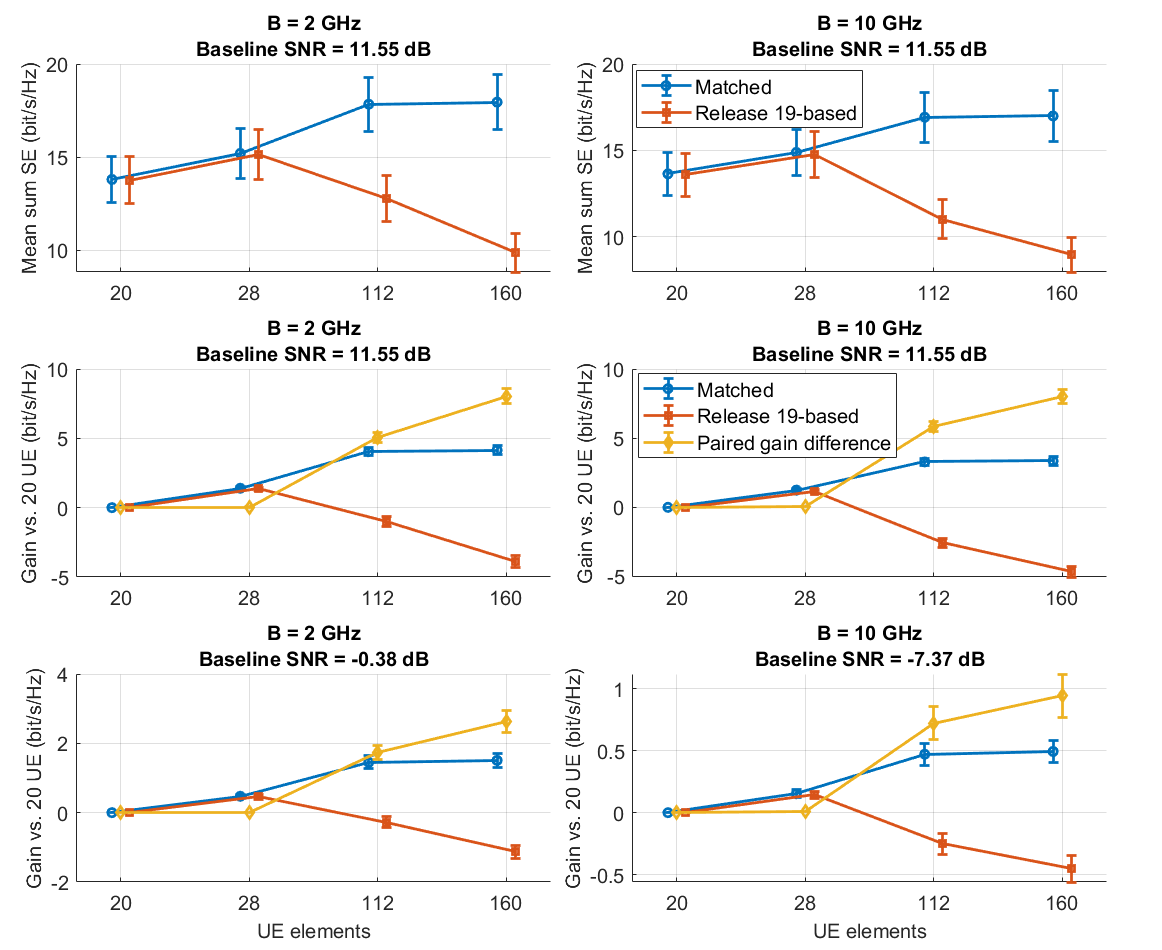}
\caption{UE-aperture dependence with 4096 BS elements under aperture-scaled SNR. Rows: mean sum spectral efficiency, its gain relative to 20 UE elements, and this gain at the lower SNR of Table~\ref{tab:uplink_simulation_parameters}; columns: 2~GHz and the extrapolated 10-GHz band. The panel titles give the SNR of the 20-element baseline, and the paired gain difference is the matched minus the Release~19-based gain. Error bars denote 95\% confidence intervals.}
\label{fig:ue_deployment_gain}
\end{figure*}
\subsubsection{BS Aperture Dependence}
\label{subsubsec:array_deployment}
The effect of enlarging the BS array to 112 UE elements under aperture-scaled SNR is shown in Fig.~\ref{fig:array_deployment_gain}. Over 2~GHz, the matched receiver gains 7.113~bit/s/Hz from 512 to 4096 elements, monotonically with the array size. The Release~19-based receiver follows it closely up to 2048 elements, but its rate then decreases, so only 2.063~bit/s/Hz of the gain is realized. Accordingly, the paired gain difference is negligible at 1024 elements (0.066~bit/s/Hz), small at 2048 (0.659~bit/s/Hz), and large at 4096 (5.050~bit/s/Hz). The same behavior is observed at the lower SNR (0.020, 0.229, and 1.742~bit/s/Hz), whereas over the extrapolated 10-GHz band the difference appears earlier, with 1.921~bit/s/Hz at 2048 elements.

The onset of this loss between 2048 and 4096 BS elements is consistent with Proposition~\ref{prop:additive_bound}: with 112 UE elements, the bound is about $0.46\lambda_0$ at 2048 and $0.93\lambda_0$ at 4096 BS elements (Section~\ref{subsec:loss_bound}), and at 4096 elements the mismatch loss reaches 28\% of the matched rate. A larger array also resolves the channel more finely in angle and range, so a given path-length error misaligns its combiner more strongly; this growing mismatch, not a lower capacity, causes the drop of the Release~19-based rate at 4096 elements.
\subsubsection{UE Aperture Dependence}
\label{subsec:loss_bound}
Conversely, Fig.~\ref{fig:ue_deployment_gain} enlarges the UE array while keeping the BS array fixed at 4096 elements. Over 2~GHz, the mismatch loss is only 0.035 and 0.074~bit/s/Hz with 20 and 28 UE elements, but 5.064 and 8.080~bit/s/Hz with 112 and 160 elements. Beyond 28 elements, the rate of the Release~19-based receiver falls below its 20-element rate, whereas the matched receiver achieves further gains, albeit more slowly beyond 112 elements.

\begin{figure}[t]
\centering
\includegraphics[width=\linewidth]{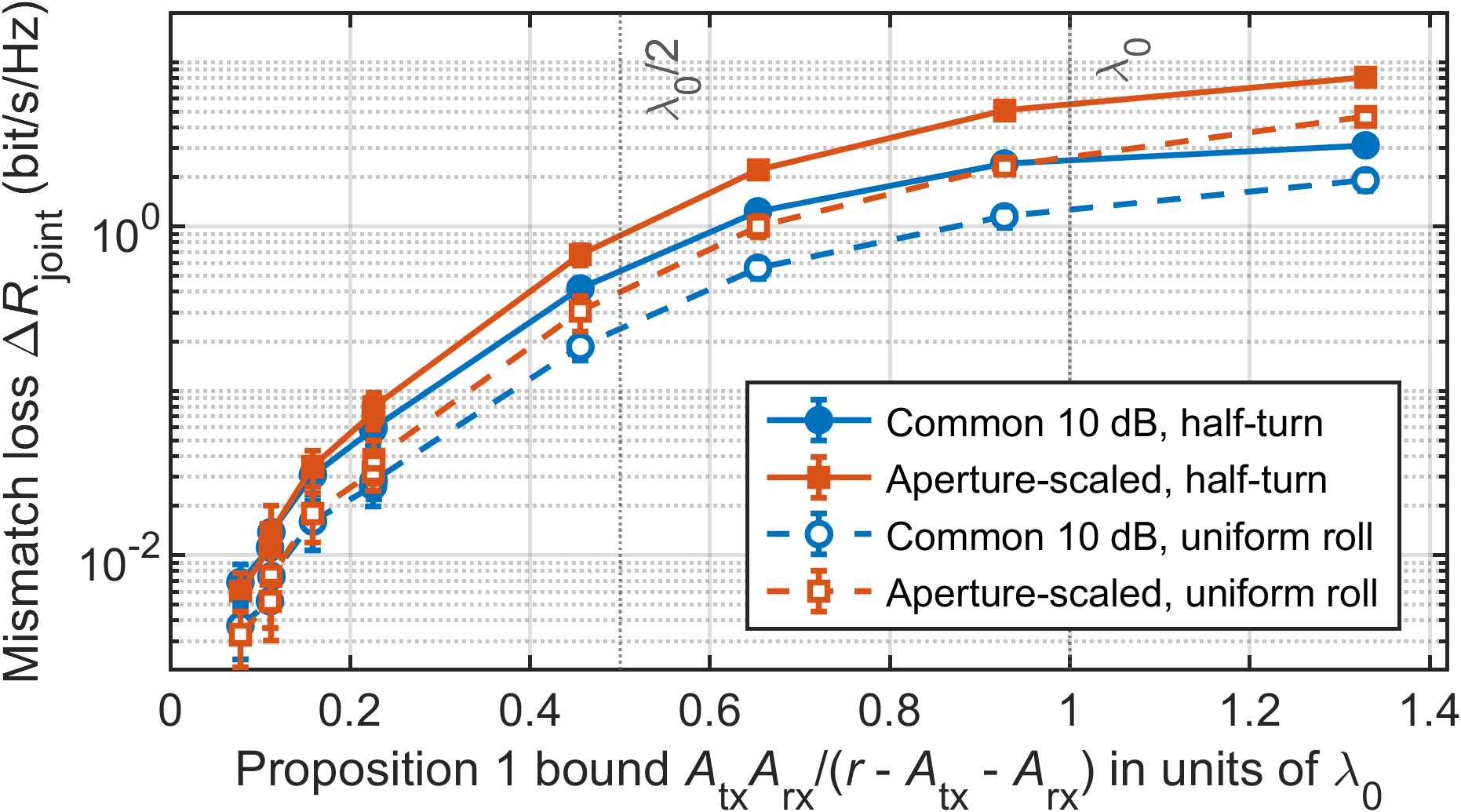}
\caption{Mean mismatch loss $\Delta R_{\rm joint}$ over 2~GHz versus the bound of Proposition~\ref{prop:additive_bound} at the 100-m link distance, for the ten layouts of Table~\ref{tab:uplink_simulation_parameters} with $N>1$, at a common 10-dB SNR and under aperture-scaled SNR, for the half-turn image orientation~\eqref{eq:general_orientation} (filled markers) and a uniformly random roll (open markers). The lines connect the layouts in order of increasing bound. Paired 95\% confidence intervals are denoted by error bars.}
\label{fig:loss_bound}
\end{figure}

The two deployment studies are combined in Fig.~\ref{fig:loss_bound}, where the mismatch loss of every layout with more than one UE element is plotted against the bound of Proposition~\ref{prop:additive_bound}. Because every NLoS reference length exceeds the 100-m link distance, the bound evaluated at 100~m is an upper bound for every ray. At a common 10-dB SNR, which removes SNR variation between layouts, the loss stays below 0.1~bit/s/Hz up to about $0.23\lambda_0$, reaches 0.419~bit/s/Hz at $0.46\lambda_0$, and exceeds 2~bit/s/Hz near $\lambda_0$. Moreover, layouts with nearly equal bounds but differently divided apertures give nearly equal losses: 0.014 and 0.011~bit/s/Hz for $512\times112$ and $2048\times28$, and 0.060 and 0.058~bit/s/Hz for $1024\times112$ and $4096\times28$. The governing quantity is thus the product of the two apertures relative to the path length and wavelength, as predicted by~\eqref{eq:mixed_term}. Consequently, a correction that is exact when one terminal has a single element can become inaccurate when both terminals have large arrays.

\subsubsection{Sensitivity to Image Orientation}
\label{subsec:orientation_sensitivity}
The roll, which is fixed by convention in~\eqref{eq:general_orientation}, changes only $\theta_l$ in~\eqref{eq:mixed_term}. In a first test, each of the 1040 specular virtual arrays is rolled so that its center and orientation are those produced by two reflections. The roll then changes by a median of $178^\circ$, so the sign of~\eqref{eq:mixed_term} is nearly reversed. However, for centered ULAs and a fixed UE beam, the carrier response of the dominant ray is essentially unchanged, and the mismatch losses in this section change by at most 0.07~bit/s/Hz. The loss is therefore governed by the strength of the joint term, not by its sign.

In a second test, the roll is drawn independently and uniformly for each specular ray, which corresponds to reflectors of arbitrary orientation. The RMS value of $|\cos\theta_l|$ over the specular rays then decreases from 0.986 for~\eqref{eq:general_orientation} to 0.697, close to $1/\sqrt2$. Accordingly, the mismatch loss for $4096\times112$ over 2~GHz under aperture-scaled SNR decreases from 5.064 to 2.321~bit/s/Hz, a paired change of $-2.743$~bit/s/Hz (95\% confidence interval $-3.013$ to $-2.473$~bit/s/Hz). The loss is lower in every drop but remains positive, and the ratio of the two losses, 0.458, is close to the ratio 0.500 of the mean values of $\cos^2\theta_l$. Over all layouts with $N>1$, bands, and SNR settings, the mean loss with a uniform roll lies between 0.42 and 0.76 of its half-turn value, and its growth with the bound and the agreement between nearly equal bounds are retained in Fig.~\ref{fig:loss_bound}. The half-turn is nevertheless kept as the reported case, for two reasons. First, both ULAs are horizontal, and for horizontal paths,~\eqref{eq:general_orientation} is the image formed by a vertical wall and the ground; because every wall and ground image keeps horizontal ULA axes horizontal, the projected axes remain nearly aligned for near-horizontal paths. Second, the exact images of Section~\ref{subsec:image_verification} likewise maximize the RMS joint term over the roll. A uniform roll therefore gives weaker axis alignment, with smaller $|\cos\theta_l|$, than expected in a street canyon.
\subsubsection{Sensitivity to Specular Power}
\label{subsec:interaction_sensitivity}
\begin{figure}[t]
\centering
\includegraphics[width=0.8\linewidth]{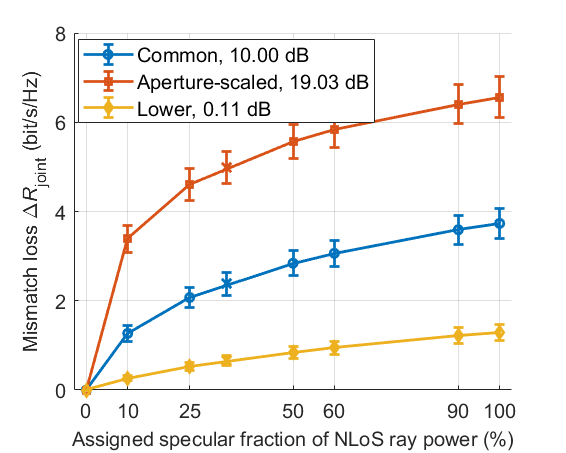}
\caption{Mean mismatch loss $\Delta R_{\rm joint}$ at the 95-GHz carrier versus the assigned specular fraction of the NLoS ray power, for 4096 BS and 112 UE elements at the three SNR settings. The unmodified stochastic powers are marked by crosses, and paired 95\% confidence intervals by error bars.}
\label{fig:specular_power_90ghz}
\end{figure}

To examine the origin of the loss, the NLoS ray power is redistributed between the specular and scattered rays at the carrier in Fig.~\ref{fig:specular_power_90ghz}. The total power, the power ratios within each class, the directions, the delays, and the UE beams are unchanged.

No loss is incurred when the specular rays carry no power, because the scattered-ray responses of the two models are identical. At a common 10-dB SNR, a 10\% specular fraction already produces a loss of 1.269~bit/s/Hz, about one third of the 3.734~bit/s/Hz obtained when all NLoS power is specular. With the unmodified stochastic powers, whose mean specular fraction is 0.34, the loss is 2.377~bit/s/Hz. A small specular fraction is therefore sufficient to cause a loss above 1~bit/s/Hz. The loss also grows with SNR, from 0.658 to 4.980~bit/s/Hz for the unmodified powers between 0.11 and 19.03~dB. At high SNR, the LMMSE combiner relies on interference suppression along the predicted user directions, so errors in these directions leave residual interference; at low SNR, the combiner approaches a matched filter and is less sensitive. The assigned fractions are sensitivity parameters rather than measured statistics.
\section{Conclusion}
\label{sec:conclusion}
A wideband NF extension of the 3GPP TR~38.901 channel model was developed in which each ray is assigned an antenna-pair delay according to its propagation mechanism: element-pair distances for LoS rays, the Release~19 effective curvature radii for scattered rays, and virtual Tx arrays, obtained from the Release~19 delay and directions alone, for specular rays. For any number of planar reflections, the virtual array reproduces the delay, both directions, and the curvature at each terminal exactly, so a Tx--Rx coupled NF description of specular rays is obtained without reflector geometry or sampled curvature radii; only the joint Tx--Rx term depends on the roll and handedness of the actual image, which the far-field parameters do not specify. This joint term is exact for a right-angle corner; in the other examined arrangements, its RMS value was reproduced to within 1.2\%, but in general neither its sign nor its pattern, and the multiuser results were insensitive to the sign. Because one delay per antenna pair sets both the carrier phase and its variation across the band, the plane-wave procedure of Clause~7.6.2.1 extends to the spherical-wave geometry of Clause~7.6.13. Carrier-only curvature corrections caused losses that grew with bandwidth even with one UE element, whereas with 112 UE elements over 2~GHz the loss was dominated by the omitted joint term.

Separate terminal corrections are exact for a fixed scattering point but, in general, not for specular reflection between extended arrays, because the moving reflection point couples the two element positions; their error is governed by the product of the two apertures relative to the path length and wavelength. In the 95-GHz UMi example, a mismatch loss above 0.1~bit/s/Hz appeared once the bound on the joint path-length error approached half a wavelength, irrespective of how the aperture product was divided between the arrays. With 4096 BS and 112 UE elements, the receiver designed from separable delays lost 5.064~bit/s/Hz in mean sum spectral efficiency over 2~GHz under aperture-scaled SNR with the half-turn orientation, and 2.321~bit/s/Hz with a uniformly random roll; this loss is a receiver-model mismatch rather than a capacity gain. Finally, a specular ray costs about as much to compute as a LoS ray, and the rays for which the additive approximation suffices are identified by the bound.
\appendices
\section{Bound on the Additive Approximation}
\label{app:additive_bound}
For a single ray, the ray index is omitted, and $\mathbf x=\mathbf x_n$, $\mathbf y=\mathbf y_m$, and $r=r_l$. The offsets are introduced continuously through
\begin{equation}
 \begin{aligned}
 F(s,t)&=\|\mathbf z(s,t)\|,\qquad s,t\in[0,1],\\
 \mathbf z(s,t)&=r\hat{\mathbf v}+t\mathbf y-s\mathbf Q\mathbf x,
 \end{aligned}
 \label{eq:bound_interpolation}
\end{equation}
so that the additive-distance error is
\begin{equation}
 \delta D=F(1,1)-F(1,0)-F(0,1)+F(0,0).
 \label{eq:bound_mixed_difference}
\end{equation}
If $r>\|\mathbf x\|+\|\mathbf y\|$, then, by the triangle inequality,
\begin{equation}
 \|\mathbf z(s,t)\|\geq r-\|\mathbf x\|-\|\mathbf y\|>0,
 \label{eq:bound_range_lower}
\end{equation}
so $F$ is twice continuously differentiable on the unit square. With $\hat{\mathbf z}=\mathbf z/\|\mathbf z\|$, its mixed derivative is
\begin{equation}
 \frac{\partial^2F}{\partial s\,\partial t}
 =-\frac{\mathbf y^{\rm T}
 (\mathbf I_3-\hat{\mathbf z}\hat{\mathbf z}^{\rm T})\mathbf Q\mathbf x}
 {\|\mathbf z\|}.
 \label{eq:bound_mixed_derivative}
\end{equation}
By the fundamental theorem of calculus in each variable,
\begin{equation}
 \delta D=\int_0^1\int_0^1
 \frac{\partial^2F(s,t)}{\partial s\,\partial t}\,ds\,dt.
 \label{eq:bound_integral}
\end{equation}
Because the transverse projection has unit operator norm and norms are preserved by $\mathbf Q$, it follows from~\eqref{eq:bound_range_lower}--\eqref{eq:bound_integral} that
\begin{equation}
 |\delta D|\leq
 \frac{\|\mathbf x\|\,\|\mathbf y\|}{r-\|\mathbf x\|-\|\mathbf y\|}.
 \label{eq:bound_pair_result}
\end{equation}
On the stated domain, this bound is nondecreasing in each offset norm, so~\eqref{eq:additive_distance_bound} is obtained by substituting $A_{\rm tx}$ and $A_{\rm rx}$, and~\eqref{eq:additive_phase_criterion} by multiplying by $2\pi f/c_0$ and maximizing over the band. Because the proof uses only the orthogonality of $\mathbf Q$ and the range condition, and requires no physical path at the intermediate points, it holds for every reflection order, roll, and handedness.
\section{Additive Delay Fit and Phase-Coherence Bound}
\label{app:additive_fit}
For a ray visible at every antenna pair, the antenna-pair delays of the reference model are collected in $\mathbf T\in\mathbb R^{M\times N}$. The row, column, and grand means of $\mathbf T$ are
\begin{equation}
 \begin{aligned}
 \bar T_{m\cdot}=\frac{1}{N}\sum_nT_{mn},
 \bar T_{\cdot n}=\frac{1}{M}\sum_m T_{mn},
 \bar T_{\cdot\cdot}=\frac{1}{MN}\sum_{m,n}T_{mn},
 \end{aligned}
 \label{eq:additive_means}
\end{equation}
and the least-squares additive fit is
\begin{equation}
 T_{mn}^{\rm LS}=\bar T_{m\cdot}+\bar T_{\cdot n}-\bar T_{\cdot\cdot}.
 \label{eq:additive_ls_solution}
\end{equation}
The residual $\mathbf T-\mathbf T^{\rm LS}$ has zero row and column sums; it is therefore Frobenius-orthogonal to every matrix with entries $a_n+b_m$, and the squared delay error is minimized by~\eqref{eq:additive_ls_solution}. With $\mathbf C_M=\mathbf I_M-\mathbf1_M\mathbf1_M^{\rm T}/M$ and $\mathbf C_N=\mathbf I_N-\mathbf1_N\mathbf1_N^{\rm T}/N$, the minimum RMSE is
\begin{equation}
 e_{\tau,\min}=\frac{\|\mathbf C_M\mathbf T\mathbf C_N\|_F}{\sqrt{MN}}.
 \label{eq:additive_min_rmse}
\end{equation}
The fitted delays need not correspond to physical curvature radii, nor need they preserve the reference delay at an unsampled array center.

For a reference complex phase matrix $\mathbf S$ and any nonzero rank-one approximation $\mathbf A=\mathbf a\mathbf b^{\rm H}$,
\begin{equation}
 |\langle\mathbf S,\mathbf A\rangle_F|
 =|\mathbf a^{\rm H}\mathbf S\mathbf b|
 \leq\sigma_1(\mathbf S)\|\mathbf a\|\,\|\mathbf b\|.
 \label{eq:rank_one_inner_product}
\end{equation}
Because $\|\mathbf A\|_F=\|\mathbf a\|\,\|\mathbf b\|$,~\eqref{eq:rank_one_bound} follows by normalization. The bound is attained by the leading singular vectors when $\mathbf a$ and $\mathbf b$ may have arbitrary complex entries, but not necessarily by unit-modulus, phase-only factors. Consequently, the phase coherence need not be maximized by minimizing the delay RMSE.

\bibliographystyle{IEEEtran}
\bibliography{Ref}

@techreport{3gppR19,
  author      = {{3GPP}},
  title       = {Study on channel model for frequencies from 0.5 to 100~{GHz}},
  type        = {Tech. Rep.},
  number      = {TR~38.901, V19.5.0 (Release~19)},
  month       = sep,
  year        = {2026}
}

@article{yun2015ray,
  author  = {Zhengqing Yun and Magdy F. Iskander},
  title   = {Ray tracing for radio propagation modeling: {P}rinciples and applications},
  journal = {IEEE Access},
  volume  = {3},
  pages   = {1089--1100},
  year    = {2015},
  doi     = {10.1109/ACCESS.2015.2453991}
}

@article{11362990,
  author  = {Shrayan Das and Peize Zhang and Pekka Ky{\"o}sti},
  title   = {A near-field extension of the {3GPP} geometry-based stochastic channel model for sub-{THz} communications},
  journal = {IEEE Antennas Wireless Propag. Lett.},
  volume  = {25},
  number  = {4},
  pages   = {1482--1486},
  month   = apr,
  year    = {2026},
  doi     = {10.1109/LAWP.2026.3657424}
}

@article{liu2023near,
  author  = {Yuanwei Liu and Zhaolin Wang and Jiaqi Xu and Chongjun Ouyang and Xidong Mu and Robert Schober},
  title   = {Near-field communications: {A} tutorial review},
  journal = {IEEE Open J. Commun. Soc.},
  volume  = {4},
  pages   = {1999--2049},
  year    = {2023}
}

@article{wang2024tutorial,
  author  = {Zhe Wang and others},
  title   = {A tutorial on extremely large-scale {MIMO} for {6G}: {F}undamentals, signal processing, and applications},
  journal = {IEEE Commun. Surveys Tuts.},
  volume  = {26},
  number  = {3},
  pages   = {1560--1605},
  year    = {2024}
}

@article{10078317,
  author  = {Yu Lu and Linglong Dai},
  title   = {Near-field channel estimation in mixed {LoS/NLoS} environments for extremely large-scale {MIMO} systems},
  journal = {IEEE Trans. Commun.},
  volume  = {71},
  number  = {6},
  pages   = {3694--3707},
  month   = jun,
  year    = {2023},
  doi     = {10.1109/TCOMM.2023.3260242}
}

@article{8290972,
  author  = {Carlos F. L{\'o}pez and Cheng-Xiang Wang},
  title   = {Novel {3-D} non-stationary wideband models for massive {MIMO} channels},
  journal = {IEEE Trans. Wireless Commun.},
  volume  = {17},
  number  = {5},
  pages   = {2893--2905},
  month   = may,
  year    = {2018},
  doi     = {10.1109/TWC.2018.2804385}
}

@article{11059909,
  author  = {Haiyang Miao and others},
  title   = {Far-field to near-field: {E}xperimental studies of {MIMO} channel characterization and modeling in the 6~{GHz} band},
  journal = {IEEE J. Sel. Areas Commun.},
  volume  = {43},
  number  = {11},
  pages   = {3889--3902},
  month   = nov,
  year    = {2025},
  doi     = {10.1109/JSAC.2025.3584502}
}

@article{10982446,
  author  = {Yiqin Wang and Chong Han and Shu Sun and Jianhua Zhang},
  title   = {Cross-far-and-near-field channel measurement and modeling in extremely large-scale movable antenna array systems},
  journal = {IEEE Trans. Antennas Propag.},
  volume  = {73},
  number  = {8},
  pages   = {5945--5960},
  month   = aug,
  year    = {2025},
  doi     = {10.1109/TAP.2025.3564761}
}

@article{decarvalho2020non,
  author  = {Elisabeth {De Carvalho} and Anum Ali and Abolfazl Amiri and Marko Angjelichinoski and Robert W. {Heath Jr.}},
  title   = {Non-stationarities in extra-large-scale massive {MIMO}},
  journal = {IEEE Wireless Commun.},
  volume  = {27},
  number  = {4},
  pages   = {74--80},
  month   = aug,
  year    = {2020},
  doi     = {10.1109/MWC.001.1900157}
}

@inproceedings{10464808,
  author    = {Tianyang Gao and Pan Tang and Lei Tian and Haiyang Miao and Zhiqiang Yuan},
  title     = {A {3GPP}-like channel simulation framework considering near-field spatial non-stationary characteristics of massive {MIMO}},
  booktitle = {Proc. IEEE Globecom Workshops (GC Wkshps)},
  address   = {Kuala Lumpur, Malaysia},
  pages     = {1493--1498},
  month     = dec,
  year      = {2023},
  doi       = {10.1109/GCWkshps58843.2023.10464808}
}

@article{yuan2023spatial,
  author  = {Zhiqiang Yuan and Jianhua Zhang and Yilin Ji and Gert Fr{\o}lund Pedersen and Wei Fan},
  title   = {Spatial non-stationary near-field channel modeling and validation for massive {MIMO} systems},
  journal = {IEEE Trans. Antennas Propag.},
  volume  = {71},
  number  = {1},
  pages   = {921--933},
  month   = jan,
  year    = {2023},
  doi     = {10.1109/TAP.2022.3218759}
}

@article{pizzo2022fourier,
  author  = {Andrea Pizzo and Luca Sanguinetti and Thomas L. Marzetta},
  title   = {Fourier plane-wave series expansion for holographic {MIMO} communications},
  journal = {IEEE Trans. Wireless Commun.},
  volume  = {21},
  number  = {9},
  pages   = {6890--6905},
  month   = sep,
  year    = {2022},
  doi     = {10.1109/TWC.2022.3152965}
}

@article{jaeckel2014quadriga,
  author  = {Stephan Jaeckel and Leszek Raschkowski and Kai B{\"o}rner and Lars Thiele},
  title   = {{QuaDRiGa}: {A} {3-D} multi-cell channel model with time evolution for enabling virtual field trials},
  journal = {IEEE Trans. Antennas Propag.},
  volume  = {62},
  number  = {6},
  pages   = {3242--3256},
  month   = jun,
  year    = {2014},
  doi     = {10.1109/TAP.2014.2310220}
}

@inproceedings{jaeckel2019d2d,
  author    = {Stephan Jaeckel and Leszek Raschkowski and Frank Burkhardt and Lars Thiele},
  title     = {A spatially consistent geometric {D2D} small-scale fading model for multiple frequencies},
  booktitle = {Proc. IEEE 90th Veh. Technol. Conf. (VTC2019-Fall)},
  address   = {Honolulu, HI, USA},
  month     = sep,
  year      = {2019},
  doi       = {10.1109/VTCFall.2019.8891407}
}

@article{liu2012cost2100,
  author  = {Lingfeng Liu and others},
  title   = {The {COST} 2100 {MIMO} channel model},
  journal = {IEEE Wireless Commun.},
  volume  = {19},
  number  = {6},
  pages   = {92--99},
  month   = dec,
  year    = {2012},
  doi     = {10.1109/MWC.2012.6393523}
}

@article{prajapati2026holographic,
  author  = {Ashutosh Prajapati and Prathapasinghe Dharmawansa and Marco {Di Renzo} and Italo Atzeni},
  title   = {{LoS+NLoS} holographic {MIMO}: {A}nalysis and application of wavenumber-division multiplexing},
  journal = {IEEE Trans. Wireless Commun.},
  volume  = {25},
  year    = {2026},
  note    = {early access},
  eprint  = {arXiv:2512.08509}
}

@misc{prajapati2026nonseparable,
  author       = {Ashutosh Prajapati and Prathapasinghe Dharmawansa and Italo Atzeni},
  title        = {Analysis of non-separable scattering in {WDM}-based {NLoS} holographic {MIMO}},
  howpublished = {arXiv:2610.03961},
  month        = oct,
  year         = {2026}
}

@article{weichselberger2006stochastic,
  author  = {Werner Weichselberger and Markus Herdin and H{\"u}seyin {\"O}zcelik and Ernst Bonek},
  title   = {A stochastic {MIMO} channel model with joint correlation of both link ends},
  journal = {IEEE Trans. Wireless Commun.},
  volume  = {5},
  number  = {1},
  pages   = {90--100},
  month   = jan,
  year    = {2006},
  doi     = {10.1109/TWC.2006.1576533}
}

@inproceedings{zugno2025near,
  author    = {Tommaso Zugno and Lutfi Samara and Tommi J{\"a}ms{\"a} and Mate Boban},
  title     = {Near-field extension for the {3GPP} geometry based stochastic channel model},
  booktitle = {Proc. 19th Eur. Conf. Antennas Propag. (EuCAP)},
  address   = {Stockholm, Sweden},
  pages     = {1--5},
  month     = mar,
  year      = {2025},
  doi       = {10.23919/EuCAP63536.2025.10999191}
}

@article{11327450,
  author  = {Huixin Xu and others},
  title   = {Near-field propagation and spatial non-stationarity channel model for 6--24~{GHz} ({FR3}) extremely large-scale {MIMO}: {A}dopted by {3GPP} for {6G}},
  journal = {IEEE J. Sel. Areas Commun.},
  volume  = {44},
  pages   = {3201--3218},
  year    = {2026},
  doi     = {10.1109/JSAC.2026.3650888}
}

@misc{poddar2025overview,
  author       = {Hitesh Poddar and others},
  title        = {Overview of {3GPP} {Release} 19 study on channel modeling enhancements to {TR} 38.901 for {6G}},
  howpublished = {arXiv:2507.19266},
  month        = jul,
  year         = {2025}
}

@techreport{thz_etsi,
  author      = {{ETSI}},
  title       = {{TeraHertz} modeling ({THz}); {C}hannel measurements and modeling in {THz} bands},
  type        = {Group Rep.},
  number      = {GR THz 003 V1.1.1},
  month       = dec,
  year        = {2024}
}

@techreport{M25410,
  author      = {{ITU-R}},
  title       = {Technical feasibility of {IMT} in bands above 100~{GHz}},
  type        = {Rep.},
  number      = {ITU-R M.2541-0},
  month       = may,
  year        = {2024}
}

@misc{delbari2026reflectors,
  author       = {Mohamadreza Delbari and George C. Alexandropoulos and Robert Schober and H. Vincent Poor and Vahid Jamali},
  title        = {Near-field multipath {MIMO} channels: {M}odeling reflectors and exploiting {NLOS} paths},
  howpublished = {arXiv:2511.20572v2},
  month        = nov,
  year         = {2026}
}

@article{hu2024reflected,
  author  = {Yaqi Hu and Mingsheng Yin and Sundeep Rangan and Marco Mezzavilla},
  title   = {Parametrization and estimation of high-rank line-of-sight {MIMO} channels with reflected paths},
  journal = {IEEE Trans. Wireless Commun.},
  volume  = {23},
  number  = {4},
  pages   = {3808--3822},
  month   = apr,
  year    = {2024},
  doi     = {10.1109/TWC.2023.3311735}
}

@inproceedings{wilding2023propagation,
  author    = {Thomas Wilding and Benjamin J. B. Deutschmann and Christian Nelson and Xuhong Li and Fredrik Tufvesson and Klaus Witrisal},
  title     = {Propagation modeling for physically large arrays: {M}easurements and multipath component visibility},
  booktitle = {Proc. Joint Eur. Conf. Netw. Commun. 6G Summit (EuCNC/6G Summit)},
  address   = {Gothenburg, Sweden},
  pages     = {204--209},
  month     = jun,
  year      = {2023},
  doi       = {10.1109/EuCNC/6GSummit58263.2023.10188223}
}

@article{11241080,
  author  = {Chongbin Chen and Jian Sun and Xiaoxu Jiang and Shikun Yao and Wensheng Zhang and Cheng-Xiang Wang},
  title   = {Near-field channel estimation for uniform planar arrays based on an end-to-end spherical wavefront channel model},
  journal = {IEEE Trans. Wireless Commun.},
  volume  = {25},
  pages   = {7065--7082},
  year    = {2026},
  doi     = {10.1109/TWC.2025.3628847}
}

@article{wang2018spatial,
  author  = {Bolei Wang and Feifei Gao and Shi Jin and Hai Lin and Geoffrey Ye Li},
  title   = {Spatial- and frequency-wideband effects in millimeter-wave massive {MIMO} systems},
  journal = {IEEE Trans. Signal Process.},
  volume  = {66},
  number  = {13},
  pages   = {3393--3406},
  month   = jul,
  year    = {2018},
  doi     = {10.1109/TSP.2018.2831628}
}

@article{myers2022infocus,
  author  = {Nitin Jonathan Myers and Robert W. {Heath Jr.}},
  title   = {{InFocus}: {A} spatial coding technique to mitigate misfocus in near-field {LoS} beamforming},
  journal = {IEEE Trans. Wireless Commun.},
  volume  = {21},
  number  = {4},
  pages   = {2193--2209},
  month   = apr,
  year    = {2022},
  doi     = {10.1109/TWC.2021.3110011}
}

@article{cui2024wideband,
  author  = {Mingyao Cui and Linglong Dai},
  title   = {Near-field wideband beamforming for extremely large antenna arrays},
  journal = {IEEE Trans. Wireless Commun.},
  volume  = {23},
  number  = {10},
  pages   = {13110--13124},
  month   = oct,
  year    = {2024},
  doi     = {10.1109/TWC.2024.3398770}
}

@incollection{gallier2011cartan,
  author    = {Jean Gallier},
  title     = {The {Cartan}--{Dieudonn{\'e}} theorem},
  booktitle = {Geometric Methods and Applications: For Computer Science and Engineering},
  edition   = {2nd},
  chapter   = {8},
  publisher = {Springer},
  address   = {New York, NY, USA},
  year      = {2011},
  doi       = {10.1007/978-1-4419-9961-0_8}
}

@article{selvan2017fraunhofer,
  author  = {Krishnasamy T. Selvan and Ramakrishna Janaswamy},
  title   = {Fraunhofer and {Fresnel} distances: {U}nified derivation for aperture antennas},
  journal = {IEEE Antennas Propag. Mag.},
  volume  = {59},
  number  = {4},
  pages   = {12--15},
  month   = aug,
  year    = {2017},
  doi     = {10.1109/MAP.2017.2706648}
}

@article{bjornson2017massive,
  author  = {Emil Bj{\"o}rnson and Jakob Hoydis and Luca Sanguinetti},
  title   = {Massive {MIMO} networks: {S}pectral, energy, and hardware efficiency},
  journal = {Found. Trends Signal Process.},
  volume  = {11},
  number  = {3--4},
  pages   = {154--655},
  year    = {2017},
  doi     = {10.1561/2000000093}
}

@inproceedings{roy2007effective,
  author    = {Olivier Roy and Martin Vetterli},
  title     = {The effective rank: {A} measure of effective dimensionality},
  booktitle = {Proc. 15th Eur. Signal Process. Conf. (EUSIPCO)},
  address   = {Pozna{\'n}, Poland},
  pages     = {606--610},
  month     = sep,
  year      = {2007}
}

@article{do2021reconfigurable,
  author  = {Heedong Do and Namyoon Lee and Angel Lozano},
  title   = {Reconfigurable {ULAs} for line-of-sight {MIMO} transmission},
  journal = {IEEE Trans. Wireless Commun.},
  volume  = {20},
  number  = {5},
  pages   = {2933--2947},
  month   = may,
  year    = {2021},
  doi     = {10.1109/TWC.2020.3045588}
}
\end{document}